\documentclass[11pt,a4paper]{article}
\usepackage{jcappub}
\usepackage{bm}
\usepackage{bbm}
\usepackage{amsmath}
\usepackage{etoolbox}
\usepackage{float}
\usepackage{mhchem}
\usepackage{gensymb}
\usepackage{color}
\usepackage{appendix}
\usepackage{hyperref}
\usepackage[section]{placeins}

\definecolor{seagreen}{rgb}{0.18, 0.55, 0.34}
\definecolor{forestgreen}{rgb}{0.13, 0.55, 0.13}

\hypersetup{
    colorlinks=true,
    linkcolor=forestgreen,
    urlcolor=forestgreen,
    filecolor=forestgreen,
    citecolor=forestgreen,
    linktoc=page
}

\def\circa#1{\,\raise.3ex\hbox{$#1$\kern-.75em\lower1ex\hbox{$\sim$}}\,}

\newcommand{\dd}{\mathrm{d}}

\newcommand{\beq}{\begin{equation}}
\newcommand{\eeq}{\end{equation}}

\newcommand{\mAp}{m_{A^\prime}}

\definecolor{seagreen}{rgb}{0.18, 0.55, 0.34}

\makeatletter
\gdef\@fpheader{}
\makeatother

\begin{document}

\makeatletter

\title{Probing Axions, Dark Photons and Gravitational Waves with the Tenerife Microwave Spectrometer}

\author[a,b]{Jorge Terol Calvo,}
\author[c]{Mateo Fernández Torreiro,}
\author[d, e]{Jorge Martín Camalich,}
\author[d, e]{José Alberto Rubiño-Martín,}
\author[d, e, f]{Ruben Zatini}

\affiliation[a]{Departament de Física, Universitat d’Alacant, 03690 Alacant, Spain}
\affiliation[b]{Istituto Nazionale di Fisica Nucleare, Sezione di Torino, via P. Giuria 1, I--10125 Torino, Italy}
\affiliation[c]{Universidade da Coruña, CITIC, Campus de Elviña, E-15071 A Coruña, Spain}
\affiliation[d]{Instituto de Astrof\'isica de Canarias, C/ V\'ia L\'actea, s/n E38205 - La Laguna, Tenerife, Spain}
\affiliation[e]{Dpto. Astrof\'isica, Universidad de La Laguna, E38206 - La Laguna, Tenerife, Spain}
\affiliation[f]{LAPTh, CNRS,  USMB, F-74940 Annecy, France}

\emailAdd{jortecal@protonmail.com}

\abstract{The Tenerife Microwave Spectrometer (TMS) will measure the cosmic microwave background spectrum at $10$--$20$\,GHz. We forecast its sensitivity to photon conversion using both the mean temperature across the band and the spectral shape. The latter benefits from an expected relative stability of $3\,\mu$K per sub-band, compared with an absolute accuracy of $91.3\,\mu$K on the band mean. For axion-like particles converting in a primordial magnetic field, the spectral shape improves on the COBE/FIRAS coupling bound by a factor of $5$--$15$ over $2\times10^{-9}$--$10^{-4}$\,eV. For comoving fields above $0.05$\,nG, photon--axion conversion could therefore leave a measurable spectral signature at couplings still allowed by astrophysical searches that do not assume axion dark matter. In the Milky Way, the observed hot gaseous halo confines the projected reach to a narrow mass window near $10^{-12}$\,eV. The most favourable halo models give a reach comparable to CAST, well above the existing X-ray limits on the coupling. For dark photons, the spectral shape improves on the COBE/FIRAS kinetic-mixing bound by about an order of magnitude over $2\times10^{-15}$--$10^{-4}$\,eV. For high-frequency gravitational waves converting into photons in a primordial magnetic field, the projected strain reach improves on ARCADE\,2 by a factor of about $44$ at $10.5$\,GHz. Conversion in the Galactic magnetic field provides a measurement independent of cosmological magnetic field uncertainties, although both channels require energy densities far above closure for a broad background.}

\maketitle
\section{Introduction}\label{Sec:Introduction}
The standard $\Lambda$CDM cosmological model predicts a nearly perfect blackbody spectrum for the Cosmic Microwave Background (CMB)~\cite{Fixsen:1996nj}. Several processes in the standard thermal history produce small departures from this spectrum, known as spectral distortions~\cite{Chluba:2011hw}. Before recombination, Silk damping dissipates small-scale primordial perturbations and heats the photon bath. Rapid Compton scattering establishes kinetic equilibrium with a nonzero photon chemical potential, producing mainly a $\mu$-type distortion. At later times, electrons heated during structure formation and reionisation upscatter CMB photons. The resulting $y$-type distortion lowers the intensity at low frequencies and raises it at high frequencies. Recombination also imprints narrow spectral lines~\cite{Chluba:2016bvg,Hu:1992dc,Zeldovich:1969ff}. Together these signals trace the thermal history of the Universe, with the $\mu$ distortion probing the primordial power spectrum on scales inaccessible to other observables.

Precisely because the standard contributions are calculable, any additional departure from the blackbody shape becomes a sensitive probe of new physics. Processes such as the oscillation of CMB photons into weakly interacting, hidden-sector particles (e.g.\ axions or dark photons), or the conversion of primordial gravitational waves into electromagnetic radiation, leave distinct frequency-dependent imprints on the CMB and thereby open a new window onto physics beyond the Standard Model (BSM) and onto elusive predictions of general relativity such as high-frequency gravitational waves (GWs).

The benchmark measurement remains that of the Far Infrared Absolute Spectrophotometer (FIRAS) aboard the Cosmic Background Explorer (COBE), which established the CMB as a blackbody to a fractional accuracy of $\sim10^{-4}$ over $60$--$600$\,GHz and whose limits on the $\mu$ and $y$ distortion parameters have stood for three decades~\cite{Fixsen:1996nj}. The Rayleigh--Jeans tail below about $30$\,GHz remains comparatively poorly constrained. Here the benchmark for an absolute measurement is the second-generation Absolute Radiometer for Cosmology, Astrophysics, and Diffuse Emission (ARCADE\,2), with uncertainties of several mK per channel across its $3$--$90$\,GHz band~\cite{Fixsen:2009xn}. Proposed space missions include PIXIE and FOSSIL~\cite{Kogut:2011xw,Aghanim:2026mii,Chluba:2019nxa}, while COSMO, BISOU and APSERa explore complementary frequency ranges from the ground or from balloons~\cite{Masi:2021azs,Maffei:2021xur,SathyanarayanaRao:2015vgh}.

CMB photons can oscillate into axion-like particles (ALPs) in magnetic fields. These oscillations have long been recognised as a probe of the ALP--photon coupling~\cite{Raffelt:1987im}, and their effect on the CMB in particular has been studied for conversion in intergalactic~\cite{Mirizzi:2005ng}, primordial~\cite{Mirizzi:2009nq,Tashiro:2013yea,Cyr:2024sbd} and Galactic~\cite{Mukherjee:2018oeb,Mehta:2025slu} magnetic fields. Dark photons, by contrast, require no external field: CMB photons acquire an effective plasma mass as they traverse the intergalactic medium and convert resonantly wherever that mass crosses $m_{A^\prime}$~\cite{Caputo:2020bdy,Caputo:2020rnx}. Finally, a stochastic background of high-frequency gravitational waves converts to photons in cosmological and Galactic magnetic fields via the inverse Gertsenshtein effect, for which the CMB itself provides among the most stringent available constraints~\cite{Domcke:2020yzq,Aggarwal:2025noe,Lella:2024dus}.

The Tenerife Microwave Spectrometer (TMS) is an instrument that will target the $10$--$20$\,GHz interval from the Teide Observatory~\cite{2020SPIE11453E..0TR,arrierolopez2026}. Its relative calibration across this band is more precise than its absolute temperature calibration. In this paper we assess which conversion signals TMS could reveal through their frequency dependence, and where its sensitivity extends into parameter space still allowed by existing observations. For conversion in the Milky Way, the dependence on sky direction supplies a further measurement. We study the isotropic signals of the ALP--photon coupling, the kinetic mixing of dark photons and a stochastic background of high-frequency GWs using both the spectral shape and the mean temperature across the band, and find that the spectral shape yields the stronger projected limits in all three cases.

The rest of the paper is organised as follows. In Sec.~\ref{Sec:TMS} we describe TMS and define the observables used in our forecasts. In Sec.~\ref{Sec:Cosmo_Conversion} we trace the evolution of spectral distortions produced by resonant conversion in the early Universe. We present our forecasts for ALPs, dark photons and high-frequency GWs in Secs.~\ref{Sec:Axions}, \ref{Sec:DP} and~\ref{Sec:GW}, respectively, and conclude in Sec.~\ref{Sec:Conclusions}. Appendix~\ref{Sec:Appendix_Galactic} describes our numerical treatment of Galactic conversion and explores how the results depend on the magnetic field and electron density models. Appendix~\ref{Sec:Appendix_Foregrounds} examines how Galactic foregrounds affect the forecasts.

\section{The Tenerife Microwave Spectrometer}\label{Sec:TMS}
The Tenerife Microwave Spectrometer is a ground-based radio telescope designed to conduct high-precision, absolute measurements of the sky brightness temperature. Covering a frequency range from $10$ to $20$\,GHz, the instrument architecture is based on a pseudo-correlation radiometric system. This design achieves stability and precision through a continuous comparison between the incoming sky signal and a temperature-controlled cryogenic reference load.

TMS will be installed at the Teide Observatory (Tenerife, Spain), at an altitude of $2400$\,m, next to the QUIJOTE experiment~\cite{2020SPIE11453E..0TR,Rubino-Martin:2023fya}, and first light is expected by the end of 2027~\cite{arrierolopez2026}. A closed-cycle helium cooler keeps the front end at $4$--$10$\,K. It contains two identical feedhorns, one viewing the sky through the cryostat window and the other an internal blackbody load held at a few kelvin. Orthomode transducers separate the two linear polarisations of each input, and each polarisation feeds a pseudo-correlation radiometer with low-noise high-electron-mobility transistor amplifiers, based on the design of the \emph{Planck} Low Frequency Instrument. 
Instead of switching between the sky and the reference load, the radiometer outputs are digitised at high speed and processed by a field-programmable gate array (FPGA), which channelises the band into $10$\,MHz channels. At a later processing stage, these channels are grouped into $40$ sub-bands of $0.25$\,GHz each.
The TMS employs an offset Gregorian optical system with a $1.49$\,m primary mirror, providing an angular resolution (FWHM) of approximately $1.6$--$2.1^\circ$ across the 10--20\,GHz band \cite{TMSoptics}.
We consider two survey strategies: a deep survey covering $\simeq3000$\,deg$^2$, targeting either the field observed by ARCADE\,2 or a similar region on the sky, and a wide survey conducted at a fixed elevation of $60^\circ$, covering $f_{\rm sky}\simeq0.44$~\cite{2020SPIE11453E..0TR}. With a sensitivity of $\simeq2$\,mK\,s$^{1/2}$ per sub-band, the $3\,\mu$K adopted below is reached in $\simeq100$\,h on a single field~\cite{2020SPIE11453E..0TR}.

The core goals of TMS are to measure the absolute sky spectrum at $10$--$20$\,GHz, with a target sensitivity to deviations from a blackbody of $10$\,Jy\,sr$^{-1}$, set by the $y$-distortion expected from reionisation and structure formation; to characterise the Galactic synchrotron and anomalous microwave emission, including the excess radio background reported by ARCADE\,2~\cite{Fixsen:2009xn}; and to provide an absolute calibration for QUIJOTE~\cite{2020SPIE11453E..0TR}. 
The relative variation in temperature across the band can be measured with substantially higher precision than the absolute band-averaged temperature for a ground-based experiment such as TMS. The latter is subject to additional calibration uncertainties, including those associated with the emission from the TMS cryostat window and the atmosphere. According to the instrument model of Ref.~\cite{arrierolopez2026}, the relative response across the band is stable at the level of a few $\mu$K, whereas a variation of $1$\,mK in the temperature of the cryogenic chain over one hour,
corresponding to the thermal stability requirement, can induce a drift of up to $91.3$\,${\mu}$K in the absolute temperature measurement. This distinction between relative and absolute temperature measurements motivates the definition of the observables in Sec.~\ref{Sec:Observables}.

\subsection{From conversion probability to observable temperature}
\label{Sec:Signal}
All three signals considered in this work are compared with the same temperature sensitivities, so we set out the conversion here once and refer back to it in each case.

In all three cases the photon mixes with another state $X$, and a conversion probability $\mathcal{P}(\nu)$ changes the photon occupation number by
\begin{equation}\label{eq:deltaf}
    \delta f_\gamma = \mathcal{P}(\nu)\,\bigl(f_X - f_\gamma\bigr)\,,
\end{equation}
with $f_X$ the occupation number of $X$: photons convert into $X$, and $X$ quanta into photons.
Axions and dark photons have no relevant background at these frequencies, $f_X\simeq0$, so they remove photons from the CMB, converting them into an invisible state. Since $I_\nu\propto\nu^3 f_\gamma$, the effect at frequency $\nu$ is then a fractional decrease of the specific intensity equal to the conversion probability,
\begin{equation}\label{eq:dIoverI}
    \frac{\delta I_\nu}{I_\nu} = -\,\mathcal{P}(\nu)\,.
\end{equation}
For conversion before recombination, Eq.~\eqref{eq:dIoverI} gives the initial deficit, produced resonantly where the plasma frequency equals the mass of $X$. The plasma subsequently reshapes it as described in Sec.~\ref{Sec:Cosmo_Conversion}.
The inverse Gertsenshtein effect instead has $f_X=f_g$, the graviton occupation number, with $f_g\gg f_\gamma$ for any detectable background, so it adds photons converted from gravitons. The added occupation number is then $\mathcal{P}f_g$, so the fractional change is set by $\mathcal{P}f_g/f_\gamma$ rather than by $\mathcal{P}$ alone.

The sensitivities quoted for TMS are temperature differences, whereas Eq.~\eqref{eq:dIoverI} is a fractional change of intensity, so the two must be related. Writing $x = h\nu/k_B T_{\rm CMB}$, a perturbation of the CMB temperature changes the occupation number as $\Delta f/f = g(x)\,\Delta T/T_{\rm CMB}$, where
\begin{equation}\label{eq:gx}
    g(x) \equiv \frac{x\,e^{x}}{e^{x}-1} = \frac{G(x)}{n_{\rm bb}(x)},
\end{equation}
with $n_{\rm bb}(x)=(e^x-1)^{-1}$ the initial blackbody and $G(x)=x e^x/(e^x-1)^2$ its temperature derivative, and $\Delta I_\nu/I_\nu = \Delta n/n$ at fixed $\nu$. Inverting this gives the thermodynamic temperature fraction
\begin{equation}\label{eq:dT}
    \frac{\Delta T(\nu)}{T_{\rm CMB}} = -\,\frac{\mathcal{P}(\nu)}{g(x)}\,,
    \qquad
    |\Delta T(\nu)| \simeq \frac{2.7255\,\mu\mathrm{K}}{g(x)}
    \left(\frac{\mathcal{P}(\nu)}{10^{-6}}\right),
\end{equation}
with $T_{\rm CMB} = 2.7255$\,K.

The factor $g(x)$ tends to unity in the Rayleigh--Jeans limit, but at TMS frequencies it is not negligible. It rises from $g = 1.091$ at $10$\,GHz to $g = 1.186$ at $20$\,GHz, so $1/g$ falls by $8\%$ across the band and the signal per unit conversion probability is tilted towards lower frequencies. The corresponding amplitude is $\simeq 2.5\,\mu$K at $10$\,GHz and $\simeq 2.3\,\mu$K at $20$\,GHz for $\mathcal{P} = 10^{-6}$. Equation~\eqref{eq:dT} sets the scale of the problem: a conversion probability of $10^{-6}$ produces a deficit comparable to the $3\,\mu$K stability of a single $0.25$\,GHz sub-band. 

\subsection[Observables and forecast assumptions]{Observables and forecast assumptions}\label{Sec:Observables}

TMS can measure the mean temperature across its band, the variation about that mean, and the difference between spectra taken in two sky directions. We use these features to build the absolute, spectral-shape and sky-difference observables, $\mathcal{O}_{\rm abs}$, $\mathcal{O}_{\rm shape}$ and $\mathcal{O}_{\rm diff}$, defined below. 

Firstly, we express the predicted signal in each sub-band as a thermodynamic temperature fraction, $d_i=\Delta T(\nu_i)/T_{\rm CMB}$, and collect the $40$ sub-bands in the vector $\mathbf d$.\footnote{For a direct photon deficit this is Eq.~\eqref{eq:dT}. For early conversion we divide the evolved fractional intensity distortion of Sec.~\ref{Sec:Cosmo_Conversion} by $g(x)$. For gravitons we use the temperature fraction obtained in Sec.~\ref{Sec:Results_GW}.} For each observable we build a signal template $\mathbf s$ from $\mathbf d$.
For data in these dimensionless units with equal, independent Gaussian errors $\sigma$, the expected signal-to-noise ratio (SNR) of a template $\mathbf s$ after fitting the nuisance amplitudes reads~\cite{Abitbol:2017vwa}
\begin{equation}\label{eq:matchedfilter}
    {\rm SNR} = \frac{\left\| \left[\mathbbm{1} - A(A^{\sf T}A)^{-1}A^{\sf T}\right] \mathbf{s} \right\|}{\sigma}\,.
\end{equation}
Here $A$ has one row per data point and one column per nuisance amplitude, each column being the spectrum of a nuisance component. The matrix in brackets subtracts the best-fitting combination of those spectra from the signal template $\mathbf s$.

We take the $3\,\mu$K relative error to be Gaussian and independent between sub-bands. We approximate the dominant calibration uncertainty by an additive offset common to all sub-bands in thermodynamic temperature. 
For our forecasts, we model this offset as a zero-mean Gaussian random variable and consider two scenarios: an optimistic case with a standard deviation of $91.3\,\mu$K, motivated by the thermal-response estimate of Ref.~\cite{arrierolopez2026}, and a pessimistic case with a standard deviation of $1$\,mK.
For each observable, Eq.~\eqref{eq:matchedfilter} is applied to a different combination of the sub-bands: $\mathcal{O}_{\rm abs}$ is limited by the absolute error, while $\mathcal{O}_{\rm shape}$ and, under the assumption below, $\mathcal{O}_{\rm diff}$ remove it and are limited by the relative error.
\begin{itemize}
    \item The \emph{absolute} observable, $\mathcal{O}_{\rm abs}$, measures the band-averaged temperature, to which the signal contributes the mean of the $40$ entries of $\mathbf d$, $\bar d$. It is one measurement with a common calibration error, so Eq.~\eqref{eq:matchedfilter} with a single data point $\mathbf s=\bar d$ and no nuisance components gives $\mathrm{SNR}_{\rm abs}=|\bar d|/\sigma_{\rm abs}$, where $\sigma_{\rm abs}$ is the absolute error divided by $T_{\rm CMB}$ (the relative error contribution is negligible). Averaging the sub-bands cannot reduce this error.

    \item The \emph{spectral-shape} observable, $\mathcal{O}_{\rm shape}$, measures the variation about the band mean. Setting $\mathbf s=\mathbf d$ and $A=\mathbf{1}$, defined as the vector of ones, in Eq.~\eqref{eq:matchedfilter} gives $\mathrm{SNR}_{\rm shape}=\|\mathbf d-\bar d\,\mathbf{1}\|/\sigma_{\rm rel}$, with $\sigma_{\rm rel}=3\,\mu{\rm K}/T_{\rm CMB}$. Subtracting the mean removes the common calibration error, whatever its size or distribution, along with the frequency-independent part of the signal. Table~\ref{tab:shapes} shows how much of each template survives, $\|\mathbf d-\bar d\,\mathbf 1\|/\|\mathbf d\|$. Under these noise assumptions, i.e.\ a covariance $C=\sigma_{\rm rel}^2\mathbbm{1}+\sigma_{\rm abs}^2\,\mathbf 1\mathbf 1^{\sf T}$ of the $40$ sub-bands, the mean and shape measurements are independent and their significances combine in quadrature, $\mathrm{SNR}^2=\mathrm{SNR}_{\rm shape}^2+\mathrm{SNR}_{\rm abs}^2$, neglecting the relative-noise contribution to the band mean.

    \item The \emph{sky-difference} observable, $\mathcal{O}_{\rm diff}$, uses the template $\mathbf d_A-\mathbf d_B$ for two pointings $A$ and $B$. We combine its $40$ entries with optimal weights, i.e.\ Eq.~\eqref{eq:matchedfilter} with $\mathbf s=\mathbf d_A-\mathbf d_B$ and no nuisance components. Independent errors in the two pointings give a noise of $\sqrt{2}\,\sigma_{\rm rel}$ per sub-band, hence $\mathrm{SNR}_{\rm diff}=\|\mathbf d_A-\mathbf d_B\|/(\sqrt2\,\sigma_{\rm rel})$. A difference of comparable magnitude in every sub-band gains a factor $\sqrt{40}$ in significance over a single sub-band. We assume that the calibration offset is unchanged between pointings, so that it cancels. Any residual drift would add a correlated uncertainty across the sub-bands.
\end{itemize}
The two operations suppress different systematic effects: projecting out a constant removes anything flat in frequency, whereas taking the difference between two pointings removes anything common to both directions, \emph{including} features with frequency structure. Galactic ALP and Galactic GW conversion produce direction-dependent signals, allowing for $\mathcal{O}_{\rm diff}$. The cosmological ALP, dark-photon and GW distortions are global, with the same monopole in every direction: subtracting two pointings removes it, leaving only anisotropies, so for these three signals only $\mathcal{O}_{\rm abs}$ and $\mathcal{O}_{\rm shape}$ apply.

\begin{table}[t]
\centering
\caption{Spectral shape of the signals across the TMS band: tilt $\Delta T(20\,{\rm GHz})/\Delta T(10\,{\rm GHz})$, fraction of the template norm that survives projection of a constant, and the resulting gain of $\mathcal{O}_{\rm shape}$ at $3\,\mu$K over $\mathcal{O}_{\rm abs}$ at $91.3\,\mu$K in the coupling ($g_{a\gamma}$, $\epsilon$ or $h_c$). Ranges run over the masses of each regime. For the Galactic ALP, the resonance window of the ENGAWA halo ($s=1$) at the pointing of Sec.~\ref{Sec:Galactic_Axions}.}
\label{tab:shapes}
\begin{tabular}{llccc}
\hline
signal & regime & tilt & surviving fraction & gain \\
\hline
cosmological ALP & frozen-in, $m_a=2\times10^{-9}$\,eV & $0.83$ & $5.6\%$ & $3.3$ \\
 & transition, $10^{-7}$\,eV & $0.79$ & $6.9\%$ & $3.7$ \\
 & $\mu$-type, $\gtrsim10^{-5}$\,eV & $0.47$ & $22.3\%$ & $6.6$ \\
Galactic ALP & resonance window & $1.84$ & $17.1\%$ & $5.8$ \\
dark photon & after recombination & $0.46$ & $22.6$--$22.9\%$ & $6.7$ \\
 & before recombination & $0.45$--$0.47$ & $21.8$--$23.2\%$ & $6.6$--$6.8$ \\
GW & broad background & $0.50$ & $20\%$ & $6.3$ \\
\hline
\end{tabular}
\end{table}

The interpretation of $\mathcal{O}_{\rm abs}$ relies on an additional assumption. Spectral distortions are measured relative to a reference blackbody, whose temperature must be specified
independently of the instrumental calibration. The uncertainties of $91.3\,\mu$K and $1$\,mK considered above characterise the absolute calibration of TMS and do not account for any uncertainty in the reference blackbody temperature. Our constraints derived from $\mathcal{O}_{\rm abs}$ assume that this temperature is known exactly and should therefore be regarded as optimistic. Allowing
the reference temperature to vary freely in the fit to the TMS data would render $\mathcal{O}_{\rm abs}$ equivalent to $\mathcal{O}_{\rm shape}$, since a shift in the reference temperature corresponds, to first order, to a frequency-independent offset in thermodynamic temperature units.
Adopting the combined CMB temperature estimate, $T_{\rm CMB}=2.72548\pm0.00057$\,K~\cite{Fixsen:2009ug}, adds a $570\,\mu$K error common to all sub-bands, which weakens the $\mathcal{O}_{\rm abs}$ limits at $91.3\,\mu$K by a factor $2.5$ and those at $1$\,mK by $7\%$. $\mathcal{O}_{\rm shape}$ and $\mathcal{O}_{\rm diff}$ do not depend on the reference temperature.

Galactic foregrounds are not included in the projections. At $10$--$20$\,GHz the sky also carries synchrotron, free-free and anomalous microwave emission, each of a few hundred $\mu$K~\cite{Abitbol:2017vwa}, far above the signals considered here and with smooth spectra that can partly mimic them. Their parameters must then be fitted together with the signal, which weakens every limit. We estimate this in Appendix~\ref{Sec:Appendix_Foregrounds}: fitted from the TMS data alone, the foregrounds remove $\mathcal{O}_{\rm abs}$ altogether and weaken $\mathcal{O}_{\rm shape}$ by up to two orders of magnitude, so the projections rely on external priors from lower-frequency surveys.

For each observable we quote the signal strength at which its expected SNR reaches $1.645$, corresponding to a one-sided $95\%$ confidence level (C.L.) for a positive amplitude. At each mass, the sensitivity curve marks the coupling that would produce a signal at this threshold. Larger couplings give a stronger signal, so the region above the curve that remains allowed by existing bounds is a target for the search. In every channel the signal is linear in a single amplitude while the conversion is weak ($g_{a\gamma}^2$, $\epsilon^2$ or $\Omega_{\rm GW}$), so the signal-to-noise is computed once at a reference value and rescaled to this threshold.

\section{Resonant conversion of CMB photons in the early Universe}\label{Sec:Cosmo_Conversion}

Before hydrogen recombination, CMB photons can convert into ALPs in a primordial magnetic field or into dark photons through kinetic mixing. For either particle, the mass determines when conversion occurs. The interaction determines which photons are removed, and the state of the plasma at conversion determines how much of the resulting distortion survives until today~\cite{Cyr:2024sbd,Chluba:2024wui,Evangelista:2026nrl}.

\subsection{The resonance and the initial photon deficit}
Before recombination the baryon density fluctuations are small, $\delta_{\rm b}\sim10^{-4}$. In this nearly homogeneous plasma, the effective photon mass is set by the free-electron density $n_e$ through the plasma frequency, $\omega_{\rm pl}^2=4\pi\alpha n_e/m_e$. For the masses that resonate before recombination, $\omega_{\rm pl}$ passes once through the mass $m_X$ of the new particle ($X=a$ or $A'$). The condition $\omega_{\rm pl}(z_{\rm con})=m_X$ fixes the conversion redshift. The probability at this resonance depends on how rapidly the photon passes through it. Along the photon path, $\dd\ell=\dd t$ in natural units, and the cosmological redshift relation gives
\begin{equation}\label{eq:gradient_cosmo}
    \left|\frac{\dd\omega_{\rm pl}^2}{\dd\ell}\right|_{z_{\rm con}}
    = m_X^2 H(z_{\rm con})\,|\lambda(z_{\rm con})|\,,
    \qquad
    \lambda(z)=\frac{\dd\ln\omega_{\rm pl}^2}{\dd\ln(1+z)}\,.
\end{equation}
Here $H$ is the expansion rate. While the ionisation fraction is constant, $n_e\propto(1+z)^3$ and $\lambda=3$. We use the same expansion and ionisation history for both particles.

The frequency dependence is simplest in terms of $x=h\nu/(k_B T_{\rm CMB})$, which is unchanged by cosmological redshift. At an isolated resonance the conversion probabilities are~\cite{Cyr:2024sbd,Chluba:2024wui}
\begin{equation}\label{eq:gamma_axion}
    P_{\gamma\to a}(x)=1-e^{-\gamma_{\rm con}x}\simeq\gamma_{\rm con}x\,,
    \qquad
    P_{\gamma\to A'}(x)=1-e^{-\gamma/x}\simeq\gamma/x\,.
\end{equation}
The dimensionless amplitudes $\gamma_{\rm con}$ and $\gamma$ are given in Secs.~\ref{Sec:Cosmo_Axions} and~\ref{Sec:Oscill_DP}, respectively. The approximations hold where the corresponding exponent is small. ALP conversion thus preferentially removes high-frequency photons, while dark-photon conversion preferentially removes low-frequency photons. In both cases the immediate change in occupation number is $\delta n_{\rm inj}(x)=-P_{\gamma\to X}(x)n_{\rm bb}(x)$, where $n_{\rm bb}(x)=(e^x-1)^{-1}$ is the initial blackbody.

\subsection{Evolution of the distortion}
For $z_{\rm con}\lesssim10^4$, Compton scattering is too slow to redistribute the remaining photons appreciably. The deficit retains its frequency dependence. For $3\times10^5\lesssim z_{\rm con}\lesssim2\times10^6$, repeated scattering brings the photons into kinetic equilibrium with the electrons while approximately conserving photon number. The surviving distortion then has the $\mu$ shape. Its amplitude depends on both the fractional energy change $\delta\rho_\gamma/\rho_\gamma$ and the fractional change in photon number density $\delta N_\gamma/N_\gamma$ at conversion, through $\mu\simeq1.401\,(\delta\rho_\gamma/\rho_\gamma-\tfrac43\delta N_\gamma/N_\gamma)$ before thermalisation losses~\cite{Cyr:2024sbd,Chluba:2024wui}. At still higher redshifts, double Compton scattering and bremsstrahlung also adjust the photon number, progressively restoring a blackbody.

We use two spectral functions to describe both particles:
\begin{equation}\label{eq:cosmo_shapes}
    G(x)=\frac{x e^x}{(e^x-1)^2}\,,\qquad
    M(x)=G(x)\left(\frac{1}{\beta_M}-\frac{1}{x}\right),\qquad
    \beta_M=2.1923\,.
\end{equation}
A small change in blackbody temperature produces $\Delta n=(\Delta T/T)G(x)$. The function $M(x)$ describes a unit $\mu$ distortion relative to a blackbody with the same photon number. Changing the reference temperature therefore adds a term proportional to $G(x)$.

To interpolate between the frozen and $\mu$ limits, let $\Delta n_{{\rm fr},X}$ and $\Delta n_{\mu,X}$ denote the frozen and fully Comptonised distortions for the same conversion event, expressed relative to the same choice of blackbody. The approximate spectrum today is~\cite{Chluba:2013vsa,Chluba:2016bvg}
\begin{equation}\label{eq:cosmo_distortion}
    \frac{\Delta I_\nu}{I_\nu} \simeq
    \frac{J_y(z_{\rm con})\,\Delta n_{{\rm fr},X}(x)
         +J_\mu(z_{\rm con})\,\Delta n_{\mu,X}(x)}{n_{\rm bb}(x)}\,.
\end{equation}
Here $J_y$ weights the frozen conversion spectrum, whose shape follows from the photons removed at resonance. The subscript $y$ names the epoch and does not imply a Compton $y$ spectrum. The weight $J_\mu$ already includes the blackbody visibility $J_{\rm bb}$, the fraction of the distortion that escapes thermalisation. Across the transition both shapes contribute, and their weighted sum approximates the solution of the kinetic equation.

The plotted absolute limits use the reference blackbody of each calculation. For ALPs it has the same photon number as the remaining radiation, and for dark photons it has the same energy density. As a check, we also fit a blackbody to each predicted spectrum over the COBE/FIRAS channels and measure the TMS distortion relative to that fit. This common prescription changes the absolute limits only slightly at the masses tested.\footnote{At $10^{-8}$, $10^{-7}$ and $10^{-5}$\,eV, adopting the common reference at fixed accuracy strengthens the absolute limits by $2.8$--$5.3\%$ for ALPs and $0.3$--$0.4\%$ for dark photons.} A change of reference adds a constant in thermodynamic temperature, so it leaves the shape observable unchanged. The uncertainty in the absolute reference temperature is discussed in Sec.~\ref{Sec:Observables}.

\section{Axions}\label{Sec:Axions}

ALPs are light pseudoscalars that arise generically in extensions of the Standard Model. The QCD axion of the Peccei--Quinn solution to the strong CP problem is the best-known example~\cite{Peccei:1977hh,Weinberg:1977ma,Wilczek:1977pj}, and string compactifications typically predict many more, with masses spread over many decades~\cite{Svrcek:2006yi,Arvanitaki:2009fg}. Most searches rely on their coupling to photons~\cite{Irastorza:2018dyq},
\begin{equation}\label{eq:Lagrangian_axion}
    \mathcal{L}_{a\gamma} = -\frac{g_{a\gamma}}{4}\,a\,F_{\mu\nu}\tilde{F}^{\mu\nu} = g_{a\gamma}\,a\,\mathbf{E}\cdot\mathbf{B}\,,
\end{equation}
where $a$ is the ALP field, of mass $m_a$, $F_{\mu\nu}$ the electromagnetic field strength and $\tilde{F}^{\mu\nu}$ its dual. In an external magnetic field this term mixes photons and ALPs~\cite{Raffelt:1987im}, so CMB photons crossing a magnetised region can convert into ALPs and leave a distortion in the spectrum. Two such regions are relevant for TMS: a primordial magnetic field, during the radiation era, and the regular magnetic field of the Milky Way. Both rest on the same mixing physics, summarised in Sec.~\ref{Sec:Oscill_Axions}, but they convert photons at different places and therefore probe different masses: $2\times10^{-9}\lesssim m_a\lesssim10^{-4}$\,eV for the cosmological conversion (Sec.~\ref{Sec:Cosmo_Axions}) and below $\sim10^{-11}$\,eV for the Galactic one (Sec.~\ref{Sec:Galactic_Axions}).

\subsection{Photon--ALP mixing}\label{Sec:Oscill_Axions}
Consider a photon of energy $\omega$ propagating along a coordinate $\ell$ through a magnetic field whose component transverse to the direction of propagation is $\mathbf{B}_T$. Only the photon polarisation parallel to $\mathbf{B}_T$ mixes with the ALP; the orthogonal one decouples. In the relativistic limit the equation of motion of the mixed pair becomes first order~\cite{Raffelt:1987im},
\begin{equation}\label{eq:EqofMotion2x2}
    \left(\omega - i\,\partial_\ell + \mathcal{M}_2\right)\begin{pmatrix} A_\parallel\\ a \end{pmatrix} = 0\,, \qquad \mathcal{M}_2 = \begin{pmatrix} \Delta_{\rm pl} & \Delta_{\gamma a} \\ \Delta_{\gamma a} & \Delta_{a} \end{pmatrix},
\end{equation}
with $\Delta_a = -m_a^2/(2\omega)$, $\Delta_{\gamma a} = g_{a\gamma}|\mathbf{B}_T|/2$, and $\Delta_{\rm pl} = -\omega_{\rm pl}^2/(2\omega)$ the effective photon mass term of the plasma, with $\omega_{\rm pl}$ the plasma frequency defined in Sec.~\ref{Sec:Cosmo_Conversion}. Over a stretch of length $L$ in which $\mathbf{B}_T$ and $n_e$ are constant, a photon polarised along $\mathbf{B}_T$ converts with probability
\begin{equation}\label{eq:oscillprob}
    P_{\gamma\to a} = \sin^2(2\vartheta)\,\sin^2\!\left(\frac{\Delta_{\rm osc}L}{2}\right),
    \qquad
    \tan 2\vartheta = \frac{2\Delta_{\gamma a}}{\Delta_{\rm pl}-\Delta_a}\,,
\end{equation}
with oscillation wavenumber $\Delta_{\rm osc} = [(\Delta_{\rm pl}-\Delta_a)^2 + 4\Delta_{\gamma a}^2]^{1/2}$. Three limits of Eq.~\eqref{eq:oscillprob} organise what follows. If the phase $\Delta_{\rm osc}L$ is small, the plasma and the ALP mass play no role and $P_{\gamma\to a}\simeq(\Delta_{\gamma a}L)^2$, independent of both $\omega$ and $m_a$. If instead the plasma term dominates, $\omega_{\rm pl}\gg m_a$, the mixing angle is small and $P_{\gamma\to a}$ oscillates with amplitude $\sin^2 2\vartheta\simeq(2g_{a\gamma}|\mathbf{B}_T|\,\omega/\omega_{\rm pl}^2)^2$: a dense plasma suppresses the conversion as $n_e^{-2}$. Finally, when $\omega_{\rm pl}=m_a$ the diagonal terms cancel and the mixing is maximal. If $n_e$ varies along the path, the photon crosses this resonance, and an isolated crossing converts it with the Landau--Zener probability~\cite{Carenza:2023nck}
\begin{equation}\label{eq:landauzener}
    P_{\gamma\to a} = 1 - \exp\left[-\frac{\pi g_{a\gamma}^2|\mathbf{B}_T|^2\,\omega}{\left|\dd\omega_{\rm pl}^2/\dd\ell\right|}\right] \simeq \frac{\pi g_{a\gamma}^2|\mathbf{B}_T|^2\,\omega}{\left|\dd\omega_{\rm pl}^2/\dd\ell\right|}\,,
\end{equation}
evaluated where $\omega_{\rm pl}=m_a$. In the weak-conversion limit this rises linearly with $\omega$. In every case $P_{\gamma\to a}\propto g_{a\gamma}^2$ while the conversion is weak, since $\Delta_{\gamma a}$ enters squared.

The two settings differ in which of these limits applies. Before recombination the Universe is homogeneous and $\omega_{\rm pl}$ falls monotonically as it expands, so every ALP mass in the range considered is crossed once, at a redshift that the mass fixes, and Eq.~\eqref{eq:landauzener} describes the whole conversion. In the Galaxy $n_e$ varies irregularly along the line of sight and spans several orders of magnitude between the disc and the halo, so no single limit holds along a whole sightline and the conversion has to be propagated numerically.

\subsection{Cosmological conversion}\label{Sec:Cosmo_Axions}
A primordial magnetic field converts CMB photons into ALPs at the redshift $z_{\rm con}$ where $\omega_{\rm pl}(z_{\rm con})=m_a$, leaving a spectral distortion~\cite{Mirizzi:2009nq,Tashiro:2013yea}. We follow the treatment of Ref.~\cite{Cyr:2024sbd}. The field is frozen into the plasma, $B(z) = B_{\rm rms}^0(1+z)^2$, with $B_{\rm rms}^0$ its comoving root-mean-square amplitude today, and the transverse component entering Eq.~\eqref{eq:landauzener} is $B_T = f\,B$. Following Ref.~\cite{Cyr:2024sbd}, we take $f=1/3$ and keep it explicit, since in the pre-recombination plasma Thomson scattering scrambles the polarisation and the simple average may not hold. For an isotropic field and unpolarised photons, averaging $B_T^2$ over directions ($2/3$) and over polarisations ($1/2$) would multiply the probability by $1/3$, i.e.\ $f=1/\sqrt3$. Our choice is therefore conservative by $\sqrt3$ in $g_{a\gamma}$; limits at any other $f$ scale as $1/f$. The amplitude itself is uncertain by six orders of magnitude: CMB anisotropies bound a scale-invariant field to $B_{\rm rms}^0\lesssim1$\,nG~\cite{Planck:2015zrl}, while the gamma-ray emission of blazars requires an intergalactic field above $7.1\times10^{-7}$\,nG for a coherence length of $\simeq1$\,Mpc~\cite{HESS:2023zwb}.

We consider $2\times10^{-9}\leq m_a\leq10^{-4}$\,eV, for which the resonance falls at $2.4\times10^3\lesssim z_{\rm con}\lesssim3.2\times10^6$, before hydrogen recombination. Lighter ALPs convert during or after recombination, where the field is harder to model: its comoving amplitude is expected to decay across recombination~\cite{Trivedi:2018ejz}, and later both the field and $n_e$ follow the growing density inhomogeneities~\cite{Caputo:2020bdy,Caputo:2020rnx}. For the pre-recombination resonances Eq.~\eqref{eq:gradient_cosmo} gives the plasma gradient at the single crossing. Substituting it into the Landau--Zener probability of Eq.~\eqref{eq:landauzener} gives the ALP amplitude in Eq.~\eqref{eq:gamma_axion}~\cite{Cyr:2024sbd},
\begin{equation}\label{eq:gamma_con}
    \gamma_{\rm con} = \frac{\pi\kappa^2(1+z_{\rm con})^4\,T_{\rm CMB}(z_{\rm con})}{m_a^2\,H(z_{\rm con})\,\lambda}\,,
    \qquad
    \kappa = g_{a\gamma}\,f\,B_{\rm rms}^0\,.
\end{equation}
The coupling and the field enter only through $\kappa$, so the data constrain $g_{a\gamma}fB_{\rm rms}^0$, and a limit on $g_{a\gamma}$ scales exactly as $1/B_{\rm rms}^0$. Following Ref.~\cite{Cyr:2024sbd}, we therefore present limits on $g_{a\gamma}$ at fixed $B_{\rm rms}^0$, as a family of curves with $f$ stated. 

The ALP removes photons preferentially from the Wien tail. Referenced, as in Ref.~\cite{Cyr:2024sbd}, to the blackbody with the same number of photons, the distortion left at $z_{\rm con}$ is $\Delta n = \gamma_{\rm con}A(x)$, with
\begin{equation}\label{eq:Ax_axion}
    A(x) = \frac{G_3}{3G_2}\,G(x) - x\,n_{\rm bb}(x)\,,
\end{equation}
where $G_k=\int x^k n_{\rm bb}(x)\,\dd x$ and $G_3/(3G_2)=0.900$. The distortion carries $\Delta\rho/\rho=-0.2307\,\gamma_{\rm con}$. Since the reference blackbody has the same photon number, this energy change fixes the $\mu$ amplitude directly. Equation~\eqref{eq:cosmo_distortion} then gives
\begin{equation}\label{eq:dIoverI_axion}
    \frac{\Delta I_\nu}{I_\nu} = \frac{\gamma_{\rm con}}{n_{\rm bb}(x)}\left[J_y(z_{\rm con})\,A(x) - 0.3231\,J_\mu(z_{\rm con})\,M(x)\right].
\end{equation}
The blackbody visibility falls to $J_{\rm bb}\simeq0.33$ at $5\times10^{-5}$\,eV and $0.04$ at $10^{-4}$\,eV. Both pieces change sign in the Wien region, $A(x)$ at $x=2.31$ ($131$\,GHz) and $M(x)$ at $x=\beta_M$ ($124.5$\,GHz). Above these frequencies, where COBE/FIRAS is most sensitive, the distortion is a deficit; across the TMS band, $x=0.18$--$0.35$, it is an \emph{excess}. The photons are removed at high frequency, so the blackbody with the same photon number is cooler than the original one, and against it the low-frequency side is in excess; the $\mu$-type distortion of an energy loss has the same sign there. Equation~\eqref{eq:dIoverI} therefore does not describe this signal; instead the observable is Eq.~\eqref{eq:dT} with $-\mathcal{P}(\nu)$ replaced by Eq.~\eqref{eq:dIoverI_axion}, i.e.\ $\Delta T/T_{\rm CMB} = (\Delta I_\nu/I_\nu)/g(x)$. Since the matched filter of Eq.~\eqref{eq:matchedfilter} depends only on the magnitude of the template, the sign does not affect the reach.

\begin{figure}[!htbp]
\begin{center}
\includegraphics[width=0.6\textwidth]{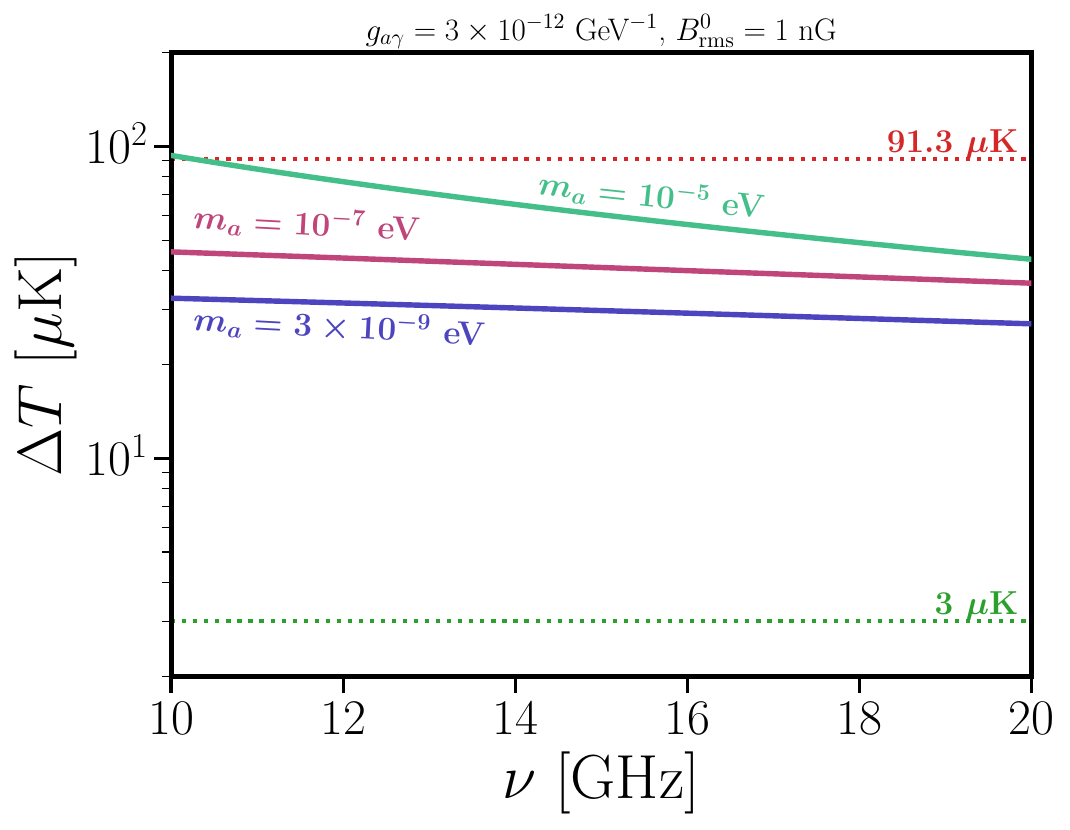}
\caption{Temperature excess induced across the TMS band by resonant photon--ALP conversion in a primordial magnetic field, for three ALP masses at $g_{a\gamma}=3\times10^{-12}$\,GeV$^{-1}$, $B_{\rm rms}^0=1$\,nG and $f=1/3$. Dotted lines mark the $3\,\mu$K relative stability of each sub-band and the $91.3\,\mu$K absolute accuracy of the band.}
\label{fig:Axion_Cosmo_Signal}
\end{center}
\end{figure}

The frequency dependence of the cosmological signal is set by $z_{\rm con}$, i.e.\ by the mass. For the lightest masses the distortion is the unprocessed $A(x)$, for which $A/n_{\rm bb}\to0.90-0.55\,x$ at low $x$, almost flat across the band; in the $\mu$ era it is $\Delta I_\nu/I_\nu\propto-M/n_{\rm bb}\to1/x$. Figure~\ref{fig:Axion_Cosmo_Signal} shows the resulting temperature excess for three benchmark masses. Unlike for the dark photon, the mass therefore changes the shape of the signal as well as its amplitude (Table~\ref{tab:shapes}): the fraction of the template that survives projection of a constant grows from $5.6\%$ to $22.3\%$, and with it the advantage of $\mathcal{O}_{\rm shape}$ at $3\,\mu$K over $\mathcal{O}_{\rm abs}$ at $91.3\,\mu$K.

We calibrate the approximate spectra with the numerical \texttt{CosmoTherm} solutions of Ref.~\cite{Cyr:2024sbd}. Across the transition and during thermalisation the approximation can overestimate the TMS signal by up to $35\%$. It also steepens the spectrum across the transition, making the uncorrected shape limit up to a factor $1.5$ too strong in $g_{a\gamma}$. We use the corrected spectra throughout.\footnote{The numerical spectra extend to $0.1$\,GHz. We match each TMS sub-band at the five available masses from $10^{-8}$ to $10^{-4}$\,eV, interpolate the ratio in $z_{\rm con}$ and hold it fixed beyond those masses. We apply the corresponding amplitude correction in the COBE/FIRAS band.} Using the FIRAS likelihood of Ref.~\cite{Caputo:2020rnx} with the CMB temperature fitted, we reproduce the coupling limit of Ref.~\cite{Cyr:2024sbd} to within $3\%$ over the full mass range. At the projected TMS limits, $\gamma_{\rm con}\lesssim4\times10^{-5}$ for shape and $\lesssim2\times10^{-2}$ for the mean even at $1$\,mK, so $\gamma_{\rm con}x\lesssim6\times10^{-3}$ throughout the band.

\begin{figure}[!htbp]
\begin{center}
\includegraphics[width=\textwidth]{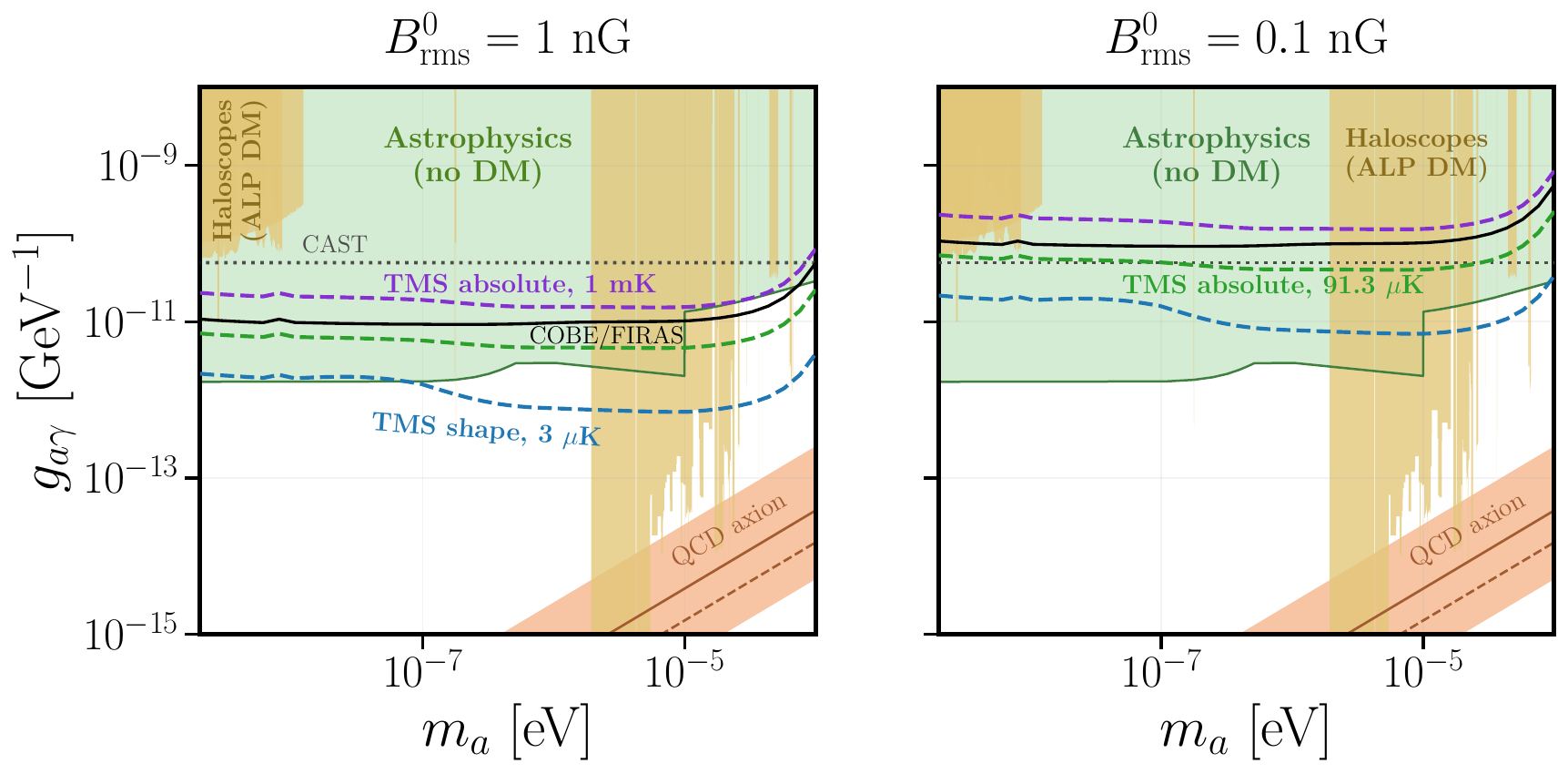}
\caption{Projected $95\%$ C.L.\ TMS sensitivity to $g_{a\gamma}$ from resonant photon--ALP conversion in a primordial magnetic field, for $B_{\rm rms}^0=1$\,nG (left) and $0.1$\,nG (right), with $f=1/3$: $\mathcal{O}_{\rm shape}$ at $3\,\mu$K and $\mathcal{O}_{\rm abs}$ at $91.3\,\mu$K and $1$\,mK (dashed), and the COBE/FIRAS limit recomputed in this work (solid). Existing bounds are from Ref.~\cite{AxionLimits}: astrophysical observations that do not assume ALP dark matter (green), searches that do (gold) and CAST~\cite{CAST:2024eil} (dotted). The peach band shows the QCD axion model range adopted in Ref.~\cite{AxionLimits}, with the KSVZ (solid brown) and DFSZ (dashed brown) benchmarks.}
\label{fig:Axion_Cosmo_Limit}
\end{center}
\end{figure}

Figure~\ref{fig:Axion_Cosmo_Limit} shows the projected reach for two values of the magnetic field, the Planck bound $B_{\rm rms}^0=1$\,nG and $0.1$\,nG; at any other field the TMS and COBE/FIRAS conversion limits scale as $1/B_{\rm rms}^0$. At $1$\,nG and $f=1/3$, $\mathcal{O}_{\rm shape}$ at $3\,\mu$K reaches $g_{a\gamma}=7.0\times10^{-13}$\,GeV$^{-1}$ at $m_a\simeq8\times10^{-6}$\,eV, and $\mathcal{O}_{\rm abs}$ at $91.3\,\mu$K reaches $4.6\times10^{-12}$\,GeV$^{-1}$ at $6.2\times10^{-6}$\,eV, against $9.2\times10^{-12}$\,GeV$^{-1}$ for COBE/FIRAS. For $\mathcal{O}_{\rm shape}$ the improvement grows from a factor $5.0$ at $2\times10^{-9}$\,eV to $14.6$ for $m_a\gtrsim10^{-5}$\,eV, following the surviving fraction above, and for $\mathcal{O}_{\rm abs}$ at $91.3\,\mu$K it is a factor $1.5$--$2.2$; at the pessimistic $1$\,mK accuracy $\mathcal{O}_{\rm abs}$ falls short of COBE/FIRAS by the same factor. Above $\simeq5\times10^{-5}$\,eV thermalisation weakens all limits together, leaving these ratios unchanged.

Figure~\ref{fig:Axion_Cosmo_Limit} also shows the existing bounds compiled in Ref.~\cite{AxionLimits}. Those that, like our signal, do not assume the ALP is the dark matter are shown in green and come from magnetic white dwarfs~\cite{Dessert:2022yqq,Benabou:2025jcv}, pulsar polar caps~\cite{Noordhuis:2022ljw} and solar ALPs seen by NuSTAR~\cite{Ruz:2024gkl}; they lie below the CAST bound~\cite{CAST:2024eil} and, at $1$\,nG, below COBE/FIRAS over most of the range. At $1$\,nG, $\mathcal{O}_{\rm shape}$ would improve on them for $m_a\gtrsim10^{-7}$\,eV, and $\mathcal{O}_{\rm abs}$ only above $10^{-5}$\,eV. Since these bounds do not depend on the field, TMS would probe new parameter space for $B_{\rm rms}^0\gtrsim0.05$\,nG, against $\gtrsim0.68$\,nG for COBE/FIRAS. Of the six decades of $B_{\rm rms}^0$ still allowed, from $7\times10^{-7}$ to $1$\,nG, TMS would thus cover only the upper $1.3$, between $0.05$ and $1$\,nG. Bounds that assume ALP dark matter (gold), mainly from haloscopes, reach far smaller couplings in narrow mass windows.

\subsection{Galactic conversion}\label{Sec:Galactic_Axions}
CMB photons can convert into ALPs in the regular magnetic field of the Milky Way, a field of a few $\mu$G coherent over kiloparsecs. The resulting deficit varies across the sky. How much conversion accumulates along a line of sight depends critically on the free electrons far from the Galactic disc. Even at a density of only $10^{-4}$\,cm$^{-3}$, a $15$\,GHz photon accumulates a plasma phase of about $10^6$ radians over $10$\,kpc. The hot gaseous halo can therefore suppress the conversion over most of the mass range while allowing it to build up near a resonance.

Disc models describe the warm ionised gas within a few kiloparsecs of the plane~\cite{Ruiz-Granados:2010xwh,Cordes:2002wz,Yao:2017kuv}. Beyond the disc their density falls towards zero. On a high-latitude sightline, light ALPs can then convert coherently over much of the magnetised path, giving the mass-independent probability discussed in Sec.~\ref{Sec:Oscill_Axions}. Recent forecasts used the thin and thick discs of NE2001 alone~\cite{Mehta:2025slu}, while earlier work treated the halo as an average density gradient~\cite{Mukherjee:2018oeb}. There is independent evidence for hot gas extending beyond the disc. A halo at about $2\times10^6$\,K is seen in O\,{\sc vii} and O\,{\sc viii} absorption and emission~\cite{Miller:2013nza,Miller:2015mb}, and contributes tens of pc\,cm$^{-3}$ to the dispersion measure (DM) towards the Large Magellanic Cloud and extragalactic sources~\cite{Miller:2015mb,Yamasaki:2019htx,Lucchini:2026engawa}. We therefore use the disc-only case to show how omitting the halo changes the forecast.

We use two descriptions of the halo. The first starts with hot gas in hydrostatic equilibrium in a Navarro--Frenk--White (NFW) potential~\cite{Yamasaki:2019htx}. We give it angular structure using the ENGAWA simulations of four Milky Way-like galaxies~\cite{Lucchini:2026engawa}. ENGAWA provides a sky map of the integrated halo DM, so we retain the radial profile and rescale its density in each direction to reproduce that column. The median all-sky DMs span $19$--$39$\,pc\,cm$^{-3}$ across the simulations, with columns below $10$\,pc\,cm$^{-3}$ towards the poles. We vary the density of the calibrated profile by a factor $s=0.3$, $1$ or $3$ to bracket the range of normalisations. Setting $s=0$ recovers the disc alone.

The second description is the $\beta$-model fitted to about $650$ O\,{\sc viii} emission-line sightlines~\cite{Miller:2015mb}. For $\beta=0.50$ and a gas metallicity of $0.3\,Z_\odot$, its normalisation to the hot-halo DM towards the Large Magellanic Cloud gives $n_e\simeq3.8\times10^{-2}(r/{\rm kpc})^{-3/2}$\,cm$^{-3}$. We add a $1$\,kpc core, which changes the density along our sightlines by less than $3\%$. Within $10$\,kpc this model is roughly an order of magnitude denser than the ENGAWA-calibrated halo along the selected directions.

For both halo models we propagate an initially unpolarised beam, neglecting the small linear polarisation of the CMB. We use the regular Jansson--Farrar field (JF12)~\cite{Jansson:2012pc} and the NE2001 disc. Rotation of the transverse field along the path couples the two photon polarisations to the ALP in succession. We keep their phases because nearby resonance crossings can interfere. Appendix~\ref{Sec:Appendix_Numerics} gives the propagation equations and convergence tests. Appendix~\ref{Sec:Appendix_MW_B} varies the field and disc models.

We select one pointing per halo at its peak conversion mass, about $5.7\times10^{-13}\sqrt{s}$\,eV for the ENGAWA family and $1.8\times10^{-12}$\,eV for the $\beta$-model. We maximise the conversion probability on a full-sky map within the TMS survey footprint ($-1.7^\circ\leq\delta\leq+58.3^\circ$ at $60^\circ$ elevation~\cite{Rubino-Martin:2023fya}) and keep that pointing fixed at every mass. These fields lie at $|b|\simeq38^\circ$--$47^\circ$ and $l=2^\circ$--$12^\circ$. For $\mathcal{O}_{\rm diff}$ we use the faintest direction within $8^\circ$ in $|b|$ as the comparison field. Reaching the assumed sensitivity requires about $100$\,h on each selected field, either in a dedicated observation or in a deep survey placed there.

\begin{figure}[t]
\begin{center}
\includegraphics[width=\textwidth]{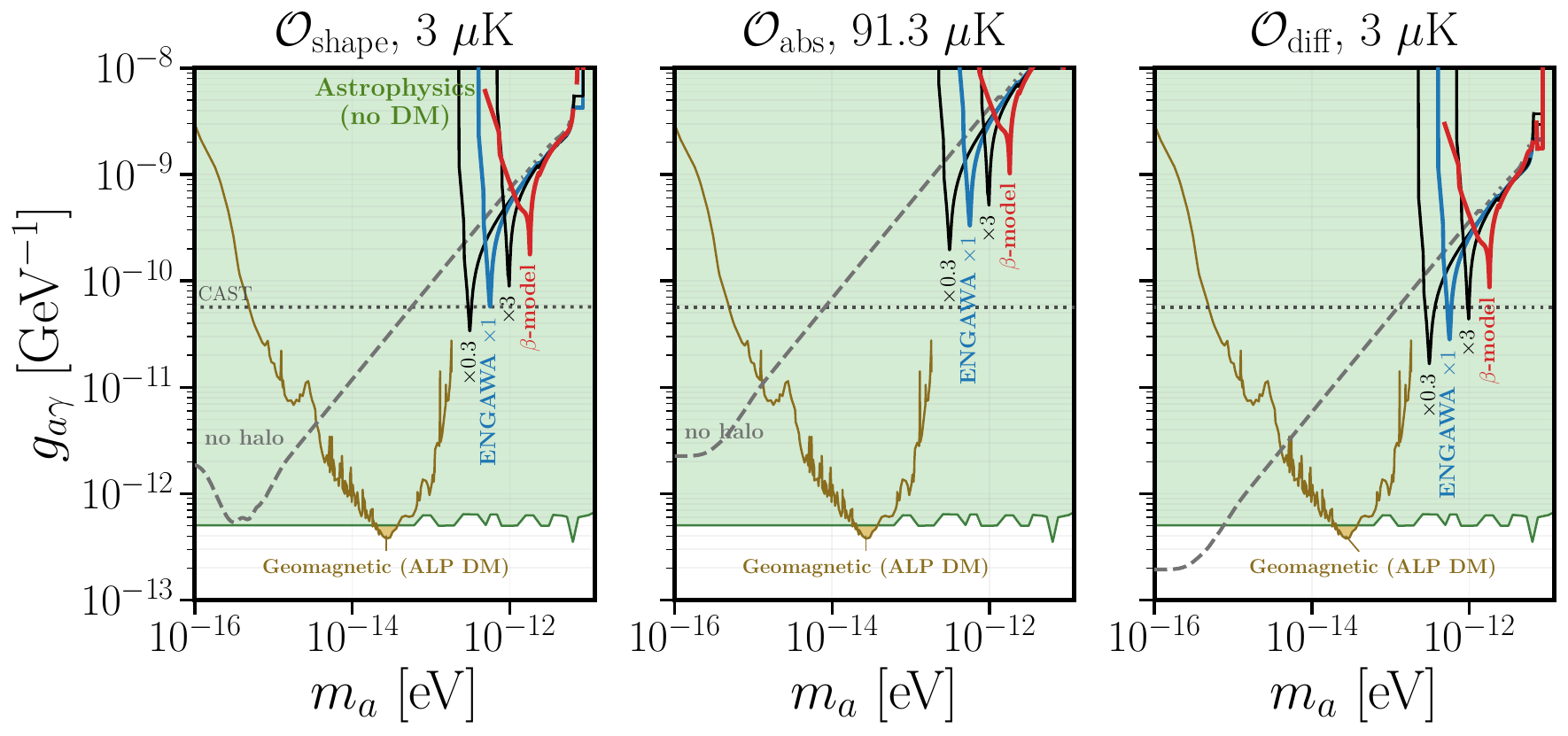}
\caption{Projected $95\%$ C.L.\ TMS sensitivity to $g_{a\gamma}$ from photon--ALP conversion in the Galactic magnetic field, for $\mathcal{O}_{\rm shape}$ at $3\,\mu$K (left), $\mathcal{O}_{\rm abs}$ at $91.3\,\mu$K (centre) and $\mathcal{O}_{\rm diff}$ at $3\,\mu$K (right, with a comparison field at a Galactic latitude within $8^\circ$), with the JF12 field and the NE2001 disc. Curves correspond to the ENGAWA-calibrated NFW halo multiplied by the factor $s$ marked next to each curve ($s=0.3$ and $3$ black, $s=1$ blue), the $\beta$-model halo (red) and no halo (dashed), each at its own pointing. The curves show the unsmoothed limits at the converged masses. The vertical edge of each halo curve marks the highest plasma frequency along its line of sight. The green region shows astrophysical bounds that do not assume ALP dark matter~\cite{AxionLimits}, and the dotted line CAST~\cite{CAST:2024eil}. The gold region outlined in brown is the geomagnetic bound, which assumes ALP dark matter~\cite{Nishizawa:2025xka}.}
\label{fig:Axion_Halo_Family}
\end{center}
\end{figure}

The disc-only curves in Fig.~\ref{fig:Axion_Halo_Family} have a plateau below $m_a\sim10^{-16}$\,eV. Near its edge the spectral-shape measurement reaches $g_{a\gamma}=5.4\times10^{-13}$\,GeV$^{-1}$ at $3.1\times10^{-16}$\,eV. Adding the halo removes the plateau and leaves a narrow resonance window. Along a high-latitude sightline the halo plasma frequency peaks near the closest approach to the Galactic centre. A slightly lighter ALP encounters two crossings with small density gradients, enhancing conversion. Above the maximum plasma frequency of the disc and halo together there is no crossing. This accounts for the sharp upper mass edge of each halo curve. In NE2001 this maximum lies in dense gas near the Sun, at about $8.6\times10^{-12}$\,eV, so each window continues into a weak branch, $g_{a\gamma}\gtrsim3\times10^{-10}$\,GeV$^{-1}$ for $\mathcal{O}_{\rm shape}$, that ends at this edge.

The narrowest dips in Fig.~\ref{fig:Axion_Halo_Family} depend on the fine structure of the electron-density model. To summarise the sensitivity across the resonance window, we compute one representative reach for each halo and observable. At each sampled mass we take the median of the converged coupling limits within about $\pm3\%$ of that mass, using limits below $10^{-8}$\,GeV$^{-1}$. We quote the smallest of these local medians. For example, the deepest dip of the blue $s=1$ curve in the left panel reaches $5.7\times10^{-11}$\,GeV$^{-1}$. Once neighbouring masses are included, the best local median is $6.4\times10^{-11}$\,GeV$^{-1}$.

Across the three ENGAWA halo normalisations ($s=0.3$, $1$ and $3$), the resonance windows lie at $3\times10^{-13}$--$10^{-12}$\,eV. The representative shape reaches span $(3.7$--$11)\times10^{-11}$\,GeV$^{-1}$, and the corresponding absolute reaches span $(2.2$--$6.1)\times10^{-10}$\,GeV$^{-1}$. The reach weakens roughly as $\sqrt s$, as expected from the inverse dependence of Eq.~\eqref{eq:landauzener} on the density gradient at the crossing. The denser $\beta$-model shifts the window to $(0.5$--$1.8)\times10^{-12}$\,eV and gives a shape reach of $2.4\times10^{-10}$\,GeV$^{-1}$.

The relevant comparison is with the bounds that do not assume ALP dark matter, here the absence of irregularities in the X-ray spectra of H1821+643~\cite{Reynes:2021bpe} and NGC~1275~\cite{Reynolds:2019uqt} (\emph{Chandra}), at $g_{a\gamma}\simeq(5$--$6)\times10^{-13}$\,GeV$^{-1}$, and the absence of hard X-rays from ALPs produced in the massive stars of M82~\cite{Ning:2024eky} and of the Galactic nuclear star cluster~\cite{Zatini:2026dpj} (NuSTAR), at $\simeq6\times10^{-13}$ and $3\times10^{-12}$\,GeV$^{-1}$, respectively. The geomagnetic search of Ref.~\cite{Nishizawa:2025xka} assumes ALP dark matter and covers only $m_a\lesssim2\times10^{-13}$\,eV, below the halo windows. For ENGAWA-like halos TMS reaches about the CAST bound, $5.8\times10^{-11}$\,GeV$^{-1}$~\cite{CAST:2024eil}, about two orders of magnitude above the astrophysical bounds, and with the $\beta$-model it falls short of CAST by a factor of about four. Since the hot halo is observed, we do not regard the disc-only reach as a forecast, but as a measure of how strongly such projections depend on the electron density far from the disc. The $\mathcal{O}_{\rm diff}$ figures also assume that the $3\,\mu$K stability holds between pointings. The dependence on the field and disc models, fixed here to JF12 and NE2001, is discussed in Appendix~\ref{Sec:Appendix_MW_B}.

\section{Dark Photons}\label{Sec:DP}

The dark photon is a hypothetical particle present in many BSM scenarios containing extra, hidden $U(1)$ gauge symmetries~\cite{Okun:1982xi,Holdom:1985ag,Fabbrichesi:2020wbt,Caputo:2021eaa}. These massive vector bosons can interact with the Standard Model primarily through kinetic mixing with the ordinary photon. This effect is described by the mixing operator in the Lagrangian, $\frac{\epsilon}{2} F_{\mu\nu} F^{\prime \mu\nu}$, where $F^{\prime \mu\nu}$ is the hidden-sector field-strength tensor and $\epsilon$ constitutes the dimensionless kinetic mixing parameter.

\subsection{Photon--dark photon mixing}\label{Sec:Oscill_DP}

Kinetic mixing allows photons to convert into dark photons even in the absence of a magnetic field. For $m_{A'}\gtrsim1.6\times10^{-9}$\,eV the resonance occurs at $z_{\rm con}\gtrsim2000$, where the homogeneous treatment of Sec.~\ref{Sec:Cosmo_Conversion} applies~\cite{Chluba:2024wui,Evangelista:2026nrl}. For lighter masses, including the recombination interval $5\times10^{-10}\lesssim m_{A'}\lesssim1.6\times10^{-9}$\,eV, we use the treatment of Refs.~\cite{Caputo:2020bdy,Caputo:2020rnx}.

\emph{Before recombination} the dark-photon amplitude in Eq.~\eqref{eq:gamma_axion} is~\cite{Chluba:2024wui}
\begin{equation}
    \gamma=\frac{\pi m_{A'}^2\epsilon^2}
    {T_{\rm CMB}(z_{\rm con})H(z_{\rm con})|\lambda(z_{\rm con})|}\,.
\end{equation}
The frozen spectrum follows from the initial deficit $-\gamma n_{\rm bb}/x$. Following Ref.~\cite{Evangelista:2026nrl}, we express it relative to a blackbody with the same energy density as the remaining photons. In this convention the two inputs to Eq.~\eqref{eq:cosmo_distortion} are
\begin{equation}
    \frac{\Delta n_{{\rm fr},A'}}{\gamma}=-\frac{n_{\rm bb}}{x}+0.09255\,G(x)\,,
    \qquad
    \frac{\Delta n_{\mu,A'}}{\gamma}=0.7593\big[M(x)-0.1785\,G(x)\big]\,.
\end{equation}
The terms proportional to $G(x)$ enforce energy matching in each limit. At the forecast limits $\gamma\lesssim2\times10^{-3}$, so the weak-conversion approximation holds throughout the TMS band.

\emph{After recombination} reionisation can produce a second crossing even in a homogeneous universe for $10^{-14}\lesssim \mAp\lesssim10^{-12}$\,eV~\cite{Chluba:2024wui}. More generally, the baryon density perturbations grow and become nonlinear at late times, with a broad one-point distribution that is commonly modelled as log-normal~\cite{Coles:1991if,Caputo:2020rnx}, and the photon plasma mass has spatial perturbations that follow the baryon density, $m_\gamma^2 \propto n_b$. A photon traversing the cosmic web encounters regions of overdensities and underdensities, experiencing multiple level crossings over an extended range of redshifts. As derived in Refs.~\cite{Caputo:2020bdy,Caputo:2020rnx}, the differential conversion probability must be averaged over these density fluctuations using the one-point probability density function (PDF) of the baryon density $p(\delta_{\rm b}; t)$. Applying Rice's formula for the average number of level crossings of a random field yields the averaged differential conversion probability
\begin{equation}\label{eq:dPdz_DP}
    \frac{\dd\langle P_{\gamma \to A'} \rangle}{\dd z} = \frac{\pi m_{A^\prime}^2 \epsilon^2}{\omega(t)} \left|\frac{\dd t}{\dd z}\right| \int \dd m_\gamma^2 \, f(m_\gamma^2;t) \, \delta_{\rm D}(m_\gamma^2 - m_{A^\prime}^2) \, m_\gamma^2  \,,
\end{equation}
where $f(m_\gamma^2; t) = p(\delta_{\rm b};t)/\overline{m_\gamma^2}$ is the PDF of the squared plasma mass at time $t$. This formulation captures resonant conversions in small-scale cosmic structures, extending the range of dark-photon masses that undergo resonance far beyond the homogeneous approximation. After recombination the converted photons are no longer reprocessed by the plasma, so the deficit $\langle P_{\gamma\to A'}\rangle(\nu)$ is itself the observable distortion.

\subsection{Prospects with TMS}\label{Sec:Results_DP}

For resonances after recombination we evaluate $\langle P_{\gamma\to A'}\rangle$ with the code of Ref.~\cite{Caputo:2020rnx}\footnote{\url{https://github.com/smsharma/dark-photons-perturbations}} and a log-normal PDF, which allows a one-to-one comparison with Ref.~\cite{Caputo:2020bdy}. Following Ref.~\cite{Caputo:2020rnx}, the variance of the PDF is taken from the upper and lower edges of a simulation-informed envelope of the nonlinear baryon power spectrum, and at each mass we keep the weaker of the two limits; they differ by at most $20\%$. The choice of PDF matters more: with the analytic PDF of Ref.~\cite{Caputo:2020rnx} the limits would be stronger by up to a factor $3.3$ for $m_{A^\prime}\lesssim3\times10^{-12}$\,eV, and identical above, so the log-normal PDF is the conservative choice.

For resonances before recombination we follow Chluba, Cyr and Johnson~\cite{Chluba:2024wui}, as developed in Ref.~\cite{Evangelista:2026nrl}, using Eq.~\eqref{eq:cosmo_distortion}. The treatment is accurate in the two limits, to the $10$--$20\%$ precision of these visibility functions~\cite{Chluba:2024wui}, and approximate across the transition, where the two weights overlap by up to about $15\%$. A full solution requires a numerical kinetic code. The public \texttt{CosmoTherm} code~\cite{Evangelista:2026izp} appeared only very recently, and we could perform only a quick check with it: solving the kinetic equation weakens the TMS limits by $2$--$5\%$ up to $5\times10^{-5}$\,eV and by $10$--$17\%$ at $8\times10^{-5}$--$10^{-4}$\,eV.

We adopt the late-time calculation below $1.6\times10^{-9}$\,eV and the pre-recombination calculation above it. Both use the same expansion and ionisation history. Before recombination the neutral-hydrogen contribution to the plasma frequency can be neglected. Extending the late-time calculation to its numerical ceiling near $10^{-7}$\,eV provides a check in the overlap. The two TMS limits agree there to within $2.5\%$, with the largest difference at the upper end where Compton scattering begins to reshape the deficit.

For both treatments we recompute the COBE/FIRAS bound with the likelihood of Ref.~\cite{Caputo:2020rnx}, fitting the CMB temperature. Before recombination this gives an $\epsilon$ limit about $25$--$40\%$ stronger than the bound inferred from the FIRAS $\mu$ limit in Refs.~\cite{Chluba:2024wui,Fixsen:1996nj}. Using the same likelihood across the mass range gives a consistent comparison with TMS.

We forecast the monopole of the dark-photon distortion. The small anisotropy induced by density perturbations~\cite{Evangelista:2026nrl} is beyond the projected reach of the sky-difference measurement.

\begin{figure}[t]
\begin{center}
\includegraphics[width=0.49\textwidth]{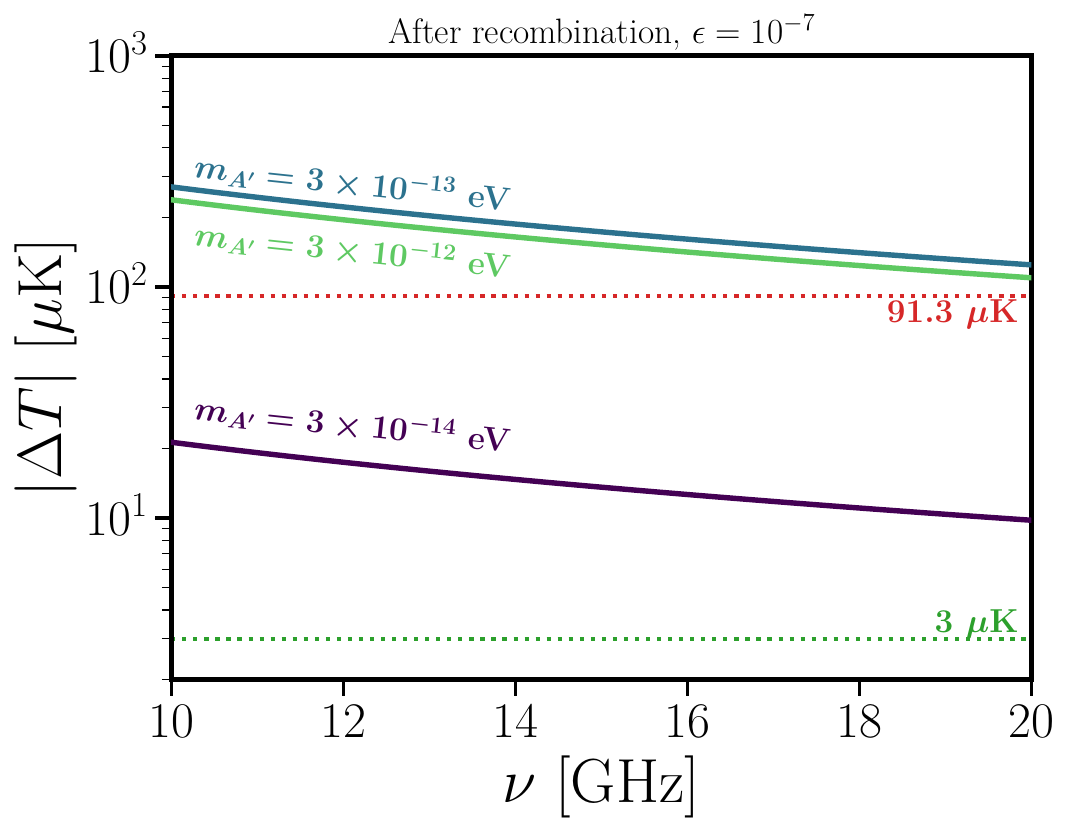}\hfill
\includegraphics[width=0.49\textwidth]{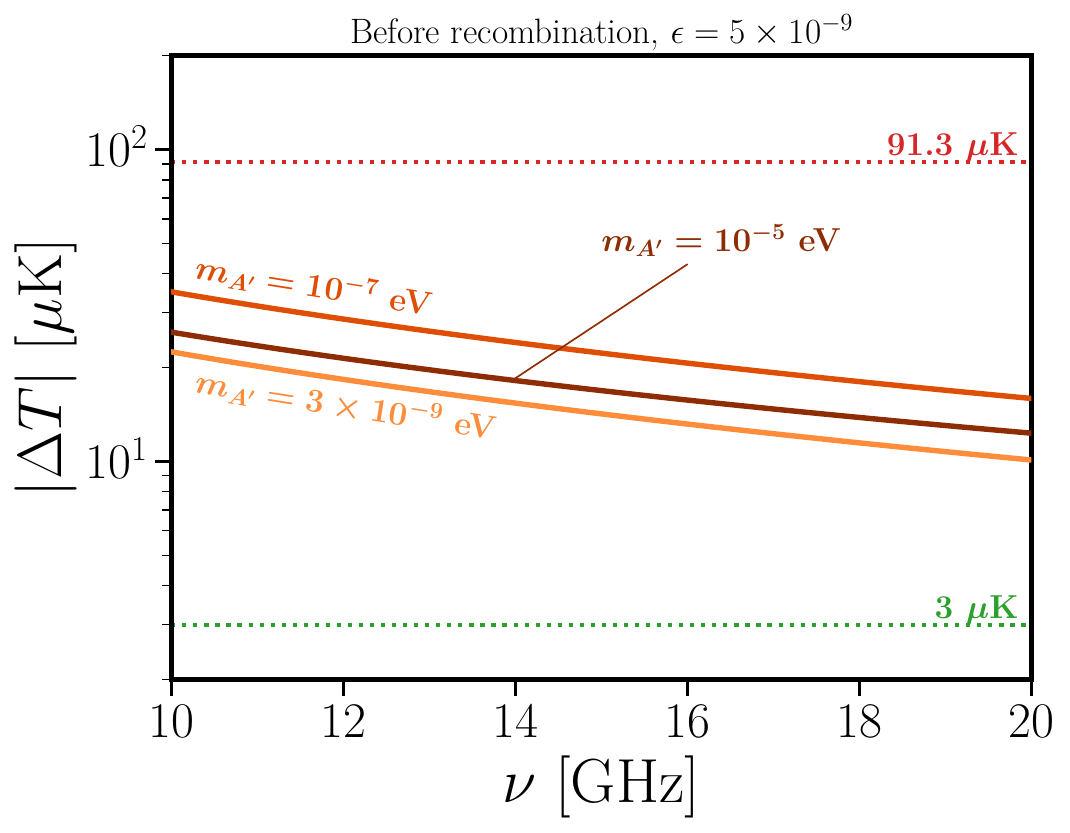}
\caption{Induced temperature deficit across the TMS band. \emph{Left:} masses that resonate after recombination, at $\epsilon = 10^{-7}$, with the PDF variance from the upper edge of the baryon power-spectrum envelope of Ref.~\cite{Caputo:2020rnx}. \emph{Right:} masses that resonate before recombination, at $\epsilon = 5\times10^{-9}$, including thermalisation~\cite{Chluba:2024wui}.}
\label{fig:DP_Signal}
\end{center}
\end{figure}

The two panels of Fig.~\ref{fig:DP_Signal} show how the temperature deficit is formed. After recombination (left), it follows directly from the averaged conversion probability through Eq.~\eqref{eq:dT}. The $1/\omega$ in Eq.~\eqref{eq:dPdz_DP} makes the fractional intensity deficit nearly proportional to $\nu^{-1}$. A small departure arises in the dark ages from neutral hydrogen, whose contribution to the squared plasma mass scales as $\omega^2(1-x_e)$~\cite{Caputo:2020rnx}. Before recombination (right), the plasma reprocesses the initial deficit according to Eq.~\eqref{eq:cosmo_distortion}. Despite the different histories, the tilt varies by less than $3\%$ from its late-time value. Changing the dark-photon mass thus mainly changes the amplitude, and the spectral-shape measurement retains its advantage throughout the mass range (Table~\ref{tab:shapes}).

\begin{figure}[t]
\begin{center}
\includegraphics[width=0.75\textwidth]{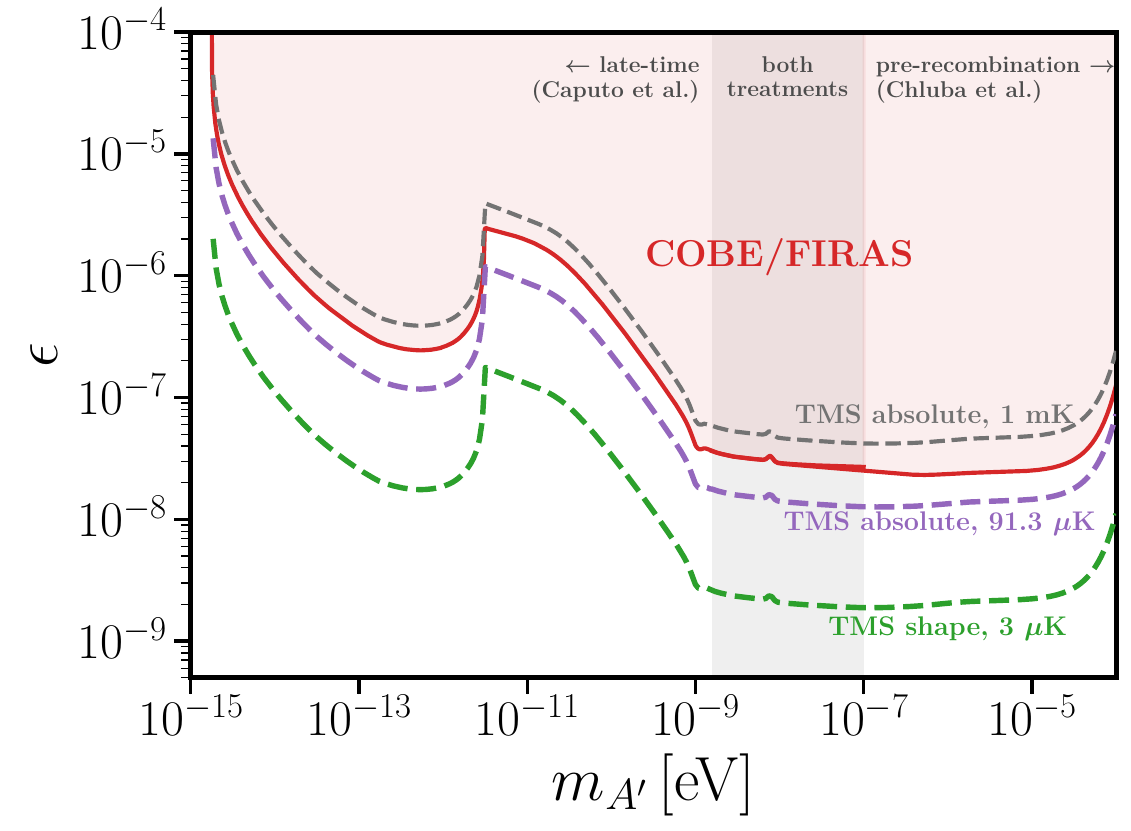} 
\caption{Projected $95\%$ C.L.\ TMS sensitivity (dashed) to the dark-photon kinetic mixing parameter, $\epsilon$, as a function of the dark-photon mass $\mAp$. The adopted calculation changes at $1.6\times10^{-9}$\,eV, from the late-time treatment~\cite{Caputo:2020bdy,Caputo:2020rnx} to the pre-recombination treatment~\cite{Chluba:2024wui}. The shaded overlap shows where the two calculations can be compared. The red-shaded region is excluded by COBE/FIRAS (solid), recomputed in this work.}
\label{fig:DP_Limit}
\end{center}
\end{figure}

Across $1.9\times10^{-15}$--$10^{-4}$\,eV, the spectral shape improves on the COBE/FIRAS kinetic-mixing bound by about an order of magnitude (Fig.~\ref{fig:DP_Limit}). Measuring the band mean at $91.3\,\mu$K improves it by about a factor of two. These gains vary little with mass because TMS and FIRAS probe the same conversion amplitude. The improvement decreases slightly between $10^{-8}$ and $3\times10^{-6}$\,eV as reprocessing grows, then becomes nearly constant. At the pessimistic $1$\,mK absolute accuracy, the band mean alone falls short of FIRAS throughout.

\section{High-frequency gravitational waves}\label{Sec:GW}

Energetic processes in the early Universe, including the annihilation of topological defects, can generate a stochastic background of high-frequency GWs~\cite{Aggarwal:2025noe}. Although direct detection at GHz frequencies is challenging, conversion into photons in a magnetic field can leave an excess in the observed microwave spectrum. This inverse Gertsenshtein effect~\cite{Gertsenshtein:1962,Boccaletti:1970pxw} has been studied in cosmological magnetic fields~\cite{Pshirkov:2009sf,Dolgov:2012be,Domcke:2020yzq}, in the Milky Way~\cite{Ito:2023nkq,Lella:2024dus}, and in the magnetospheres of Galactic neutron stars~\cite{Dandoy:2024oqg}.

As for ALPs, we consider both cosmological and Galactic conversion. Both produce a temperature excess that falls across the TMS band for a background with $\Omega_{\rm GW}(\nu)$ constant over the band. Galactic conversion also imprints the angular structure of the magnetic field and electron density, allowing the sky-difference measurement of Sec.~\ref{Sec:Observables}.

\subsection{Graviton--photon conversion}\label{Sec:Oscill_GW}
The conversion probability follows from solving the linearised Einstein equations for the metric perturbation $h_{\mu\nu}$ alongside Maxwell's equations for the electromagnetic vector potential $A^\mu$. For a wave propagating along a direction $\ell$ in a transverse magnetic field $B$, the system reduces to~\cite{Raffelt:1987im,Domcke:2020yzq}
\begin{align}
    \left(\Box + \omega_{\rm pl}^2/c^2 \right) A_\lambda = - B \partial_\ell h_\lambda\,, \qquad
    \Box h_\lambda = \kappa_g^2 B \partial_\ell A_\lambda\,,
\end{align}
where $\lambda$ labels the polarisation states, $\kappa_g = (16\pi G)^{1/2}/c^2$ is the gravitational coupling, and $\omega_{\rm pl}$ is the plasma frequency. The effective photon mass suppresses conversion. For a cosmological field, conversion is therefore most efficient during the dark ages, between photon decoupling ($z_{\rm dec}\simeq1100$) and reionisation ($z_{\rm rei}\simeq10$), when the free-electron fraction $x_e(z)$ is small.

Integrating the conversion rate over the line of sight in an adiabatically expanding Universe yields the total conversion probability
\begin{equation}
    \mathcal{P} \simeq 6.3\times 10^{-19} \left( \frac{B_{\rm rms}^0}{\text{nG}} \right)^2 \left( \frac{\omega_0}{T_0} \right)^2 \left( \frac{\text{Mpc}}{\Delta \ell_0}\right) \left( \frac{{\cal I}(z_{\rm ini})}{10^6}\right)\!,
\label{eq:intf}
\end{equation}
where $B_{\rm rms}^0$ is the comoving cosmic magnetic field strength, as in Sec.~\ref{Sec:Cosmo_Axions}, $T_0$ is the current CMB temperature, $\Delta \ell_0$ is the comoving length over which the magnetic field and the electron density can be taken as uniform, and ${\cal I}(z_{\rm ini}) = \int_0^{z_{\rm ini}}{\rm d}z\,(1+z)^{-3/2}x_e^{-2}(z)$ integrates the ionisation history~\cite{Domcke:2020yzq}, taken from Ref.~\cite{Kunze:2015noa}.

\subsection{Signal and cosmological prospects with TMS}\label{Sec:Results_GW}
Gravitons converting into photons add photons to the CMB at the frequency of the incident gravitational wave. The reverse process removes photons at the same frequency. The net change therefore depends on the difference between the graviton and photon occupation numbers, $\delta f_\gamma=\mathcal{P}(f_g-f_\gamma)$, as in Eq.~\eqref{eq:deltaf}~\cite{Domcke:2020yzq}.

We denote the GW energy density per logarithmic frequency interval, in units of the critical density $\rho_c$, by $\Omega_{\rm GW}(\nu)$, and the total photon energy density by $\Omega_\gamma=\pi^2 T^4/(15\rho_c)$. In the Rayleigh--Jeans approximation, the two occupation numbers are equal when
\begin{equation*}
    \frac{\Omega_{\rm GW}}{\Omega_\gamma}
    =\frac{15}{\pi^4}\left(\frac{\omega}{T}\right)^3 .
\end{equation*}
Every background within the projected TMS reach lies far above this threshold, so $f_g\gg f_\gamma$ and the reverse process can be neglected. The fractional photon excess is then
\begin{equation}\label{eq:gwdistortion}
  \frac{\delta f_\gamma}{f_\gamma}
  = \frac{\pi^4}{15}\left(\frac{T}{\omega}\right)^{3}
    \mathcal{P}\,\frac{\Omega_{\rm GW}}{\Omega_\gamma}\,.
\end{equation}
With the Rayleigh--Jeans normalisation $f_\gamma\simeq T/\omega$ used here, the left-hand side agrees with the thermodynamic temperature fraction $\Delta T/T_{\rm CMB}$ to about $1\%$ across the TMS band. We therefore compare it directly with the TMS temperature sensitivity, without an additional factor of $1/g(x)$ (see Sec.~\ref{Sec:TMS}, Eq.~\eqref{eq:dT}).

For cosmological conversion we collect the magnetic-field and ionisation-history dependence into $s\equiv(T_0/\omega_0)^2\mathcal P$. Following Ref.~\cite{Domcke:2020yzq}, we adopt $s=10^{-37}$ and $10^{-19}$ as benchmarks spanning the range considered there. Equation~\eqref{eq:intf} shows that $s\propto (B_{\rm rms}^0)^2{\cal I}/\Delta\ell_0$: both the uncertain field strength discussed in Sec.~\ref{Sec:Cosmo_Axions} and its coherence length affect the forecast. Once $s$ is fixed, the signal depends only on $s\,\Omega_{\rm GW}$.

\begin{figure}[t]
\begin{center}
\includegraphics[width=0.7\textwidth]{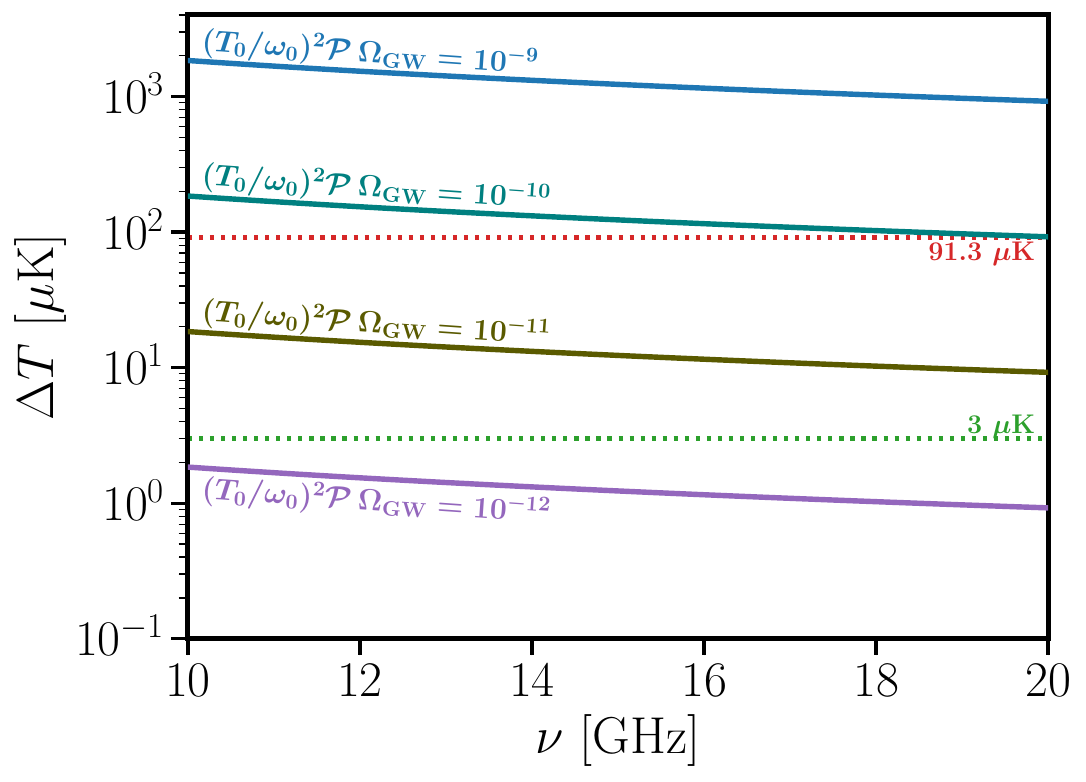}
\caption{Induced temperature excess across the TMS band for several values of $(T_0/\omega_0)^2\mathcal{P}\,\Omega_{\rm GW}$, the only combination of cosmic magnetic field and GW abundance on which the signal depends.}
\label{fig:GW_Signal}
\end{center}
\end{figure}

We assume $\Omega_{\rm GW}$ is constant across the TMS band. Combining Eqs.~\eqref{eq:intf} and~\eqref{eq:gwdistortion} then gives
\begin{equation}\label{eq:gwshape}
  \frac{\delta f_\gamma}{f_\gamma}
  = \frac{\pi^4}{15}\left(\frac{T}{\omega}\right) s\,
    \frac{\Omega_{\rm GW}}{\Omega_\gamma}
  \;\propto\; \nu^{-1}.
\end{equation}
The excess thus falls by a factor of two between $10$ and $20$\,GHz. Figure~\ref{fig:GW_Signal} shows this spectrum for several values of $s\,\Omega_{\rm GW}$. A weaker field and a stronger background can give the same excess.

Within the TMS band the dark-photon and GW distortions have nearly the same shape (Table~\ref{tab:shapes}), so their frequency dependence alone separates them only weakly; they differ in sign, the dark-photon distortion being a deficit and the GW one an excess.

\begin{figure}[t]
\begin{center}
\includegraphics[width=0.75\textwidth]{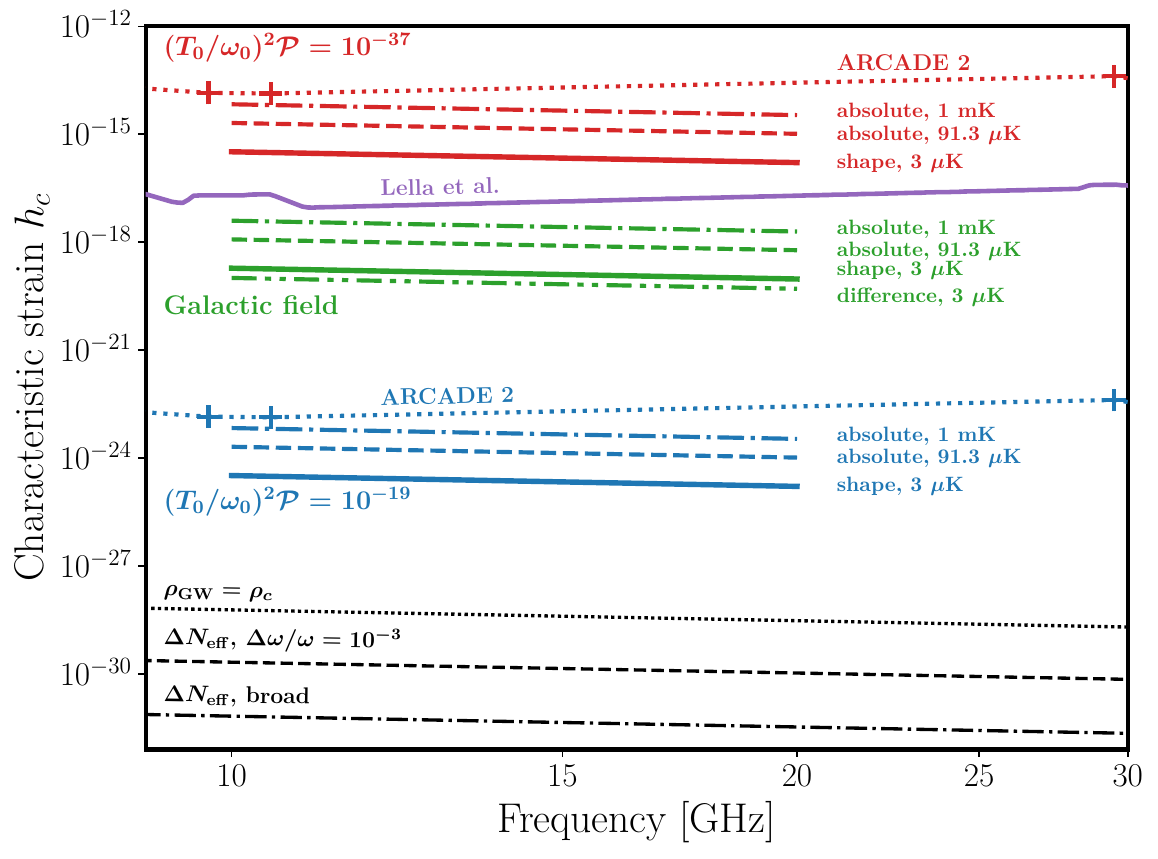}
\caption{Projected $95\%$ C.L.\ TMS sensitivity to the characteristic strain $h_c$ of a stochastic high-frequency gravitational-wave background, with $\Omega_{\rm GW}$ constant across the band, for $\mathcal{O}_{\rm shape}$ at $3\,\mu$K (solid) and $\mathcal{O}_{\rm abs}$ at $91.3\,\mu$K (dashed) and $1$\,mK (dash-dotted). Blue and red denote cosmological conversion for $s=10^{-19}$ and $10^{-37}$, respectively. Green denotes conversion in the Galactic field (JF12, NE2001 disc, ENGAWA-calibrated halo), for which the dash-dot-dotted curve shows $\mathcal{O}_{\rm diff}$ at $3\,\mu$K. Dotted curves are the $95\%$ C.L.\ ARCADE\,2 bounds for each cosmic field, computed here from the data of Ref.~\cite{Fixsen:2009xn}, with markers at its channels. The purple curve is the bound of Ref.~\cite{Lella:2024dus} from Galactic conversion. Black lines show the $\Delta N_{\rm eff}$ bound for a broad and a peaked ($\Delta\omega/\omega=10^{-3}$) spectrum and the closure density~\cite{Domcke:2020yzq}.}
\label{fig:GW_strain}
\end{center}
\end{figure}

Figure~\ref{fig:GW_strain} gives the projections, with the limits on $\Omega_{\rm GW}$ expressed as a characteristic strain through~\cite{Domcke:2020yzq,Aggarwal:2025noe}
\begin{equation}\label{eq:hc}
  h_c = \left(\frac{3H_0^2}{4\pi^2}\,\frac{\Omega_{\rm GW}}{\nu^2}\right)^{1/2}.
\end{equation}
For comparison, we apply Eqs.~\eqref{eq:intf}--\eqref{eq:hc} to the ARCADE\,2 data, using the measured channel uncertainties $\sigma_i$ between $3$ and $31$\,GHz~\cite{Fixsen:2009xn}. As in Ref.~\cite{Domcke:2020yzq}, we attribute the measured excess to astrophysical foregrounds and bound an additional photon component by $\delta f_\gamma/f_\gamma\leq1.645\,\sigma_i/T_{\rm CMB}$ in each channel. This gives the same one-sided $95\%$ C.L.\ as the TMS forecast.

At $10.5$\,GHz the TMS spectral-shape measurement would improve on this strain bound by a factor of about $44$ for each cosmological benchmark. The band mean would improve it by about $7$ at $91.3\,\mu$K and about $2$ at $1$\,mK. These gains describe the sensitivity of the radio measurement; even the strongest projected limit corresponds to an energy density far above closure, as discussed in Sec.~\ref{Sec:GW_Interpretation}.

Reference~\cite{He:2023xoh} instead attributed the entire ARCADE\,2 excess to converted gravitons. At $9.7$\,GHz this gave $\Omega_{\rm GW}\lesssim7\times10^{10}$ for a field of $0.1$\,nG coherent over $1$\,Mpc ($s\simeq4\times10^{-20}$). At that field TMS would reach a sensitivity of $\Omega_{\rm GW}\simeq8\times10^7$ from the spectral shape. The same reference forecast a reach of order $10^2$ at $1$\,THz for spectrometers such as PIXIE, where the CMB occupation number is exponentially suppressed.

\subsection{Conversion in the Galactic magnetic field}\label{Sec:Galactic_GW}
Conversion in the regular Galactic magnetic field provides a second channel with a direction-dependent amplitude. Unlike resonant Galactic ALP conversion, it has no mass parameter that can cancel the plasma term. Using the sign convention of Sec.~\ref{Sec:Oscill_Axions}, the relevant mixing term and the magnitude of the plasma term are
\begin{align}
    \Delta_{g\gamma} &= \frac{\kappa_g B_T}{2}
    \simeq8.8\times10^{-10}\left(\frac{B_T}{\mu{\rm G}}\right)\,{\rm kpc}^{-1}, \\
    |\Delta_{\rm pl}| &= \frac{\omega_{\rm pl}^2}{2\omega}
    \simeq1.7\times10^{7}\left(\frac{n_e}{10^{-2}\,{\rm cm}^{-3}}\right)
    \left(\frac{15\,{\rm GHz}}{\nu}\right)\,{\rm kpc}^{-1}.
\end{align}
For a massless graviton, the wavenumber mismatch is $q_g=\Delta_{\rm pl}$. At the reference density and frequency, the oscillation length is $2\pi/|q_g|\simeq4\times10^{-4}$\,pc, far below the scales constrained by the Galactic models used here. Analytic integration can handle a rapidly varying phase for specified field and density profiles, as in the ALP calculation, but cannot determine magnetic structure absent from those profiles. We therefore state the averaging prescription used for the GW forecast explicitly.

Following Ref.~\cite{Lella:2024dus}, we approximate each sightline by a homogeneous domain of length $L=20$\,kpc. Its field strength is the magnitude of the vector-averaged transverse field, and its electron density is the path average:
\begin{equation*}
    \langle B_T\rangle\equiv\left|\frac{1}{L}\int_0^L\mathbf B_T\,\dd\ell\right|,
    \qquad
    \langle n_e\rangle\equiv\frac{1}{L}\int_0^L n_e\,\dd\ell.
\end{equation*}
In the weak-mixing limit, averaging over the rapid oscillations gives
\begin{equation}\label{eq:P_gal_gw}
    \mathcal{P}\simeq2\left(\frac{\Delta_{g\gamma}}{|\Delta_{\rm pl}|}\right)^{2}
    \simeq5.2\times10^{-33}\left(\frac{\langle B_T\rangle}{\mu{\rm G}}\right)^{2}\left(\frac{10^{-2}\,{\rm cm}^{-3}}{\langle n_e\rangle}\right)^{2}\left(\frac{\nu}{15\,{\rm GHz}}\right)^{2}.
\end{equation}
Here the mixing terms are evaluated at the sightline averages. Reference~\cite{Lella:2024dus} found this approximation conservative in its comparison with propagation through the smooth JF12 field, while also identifying numerical difficulties at low frequencies. We therefore treat Eq.~\eqref{eq:P_gal_gw} as a modelling prescription, rather than a converged propagation result at TMS frequencies. The forecasts include only the regular field. A zero-mean random component can add to the ensemble-averaged probability through its power at the oscillation scale (Appendix~\ref{Sec:Appendix_Turbulence}). Averaging the field before computing the probability omits this contribution; the spread among regular-field models does not establish that turbulence is negligible.

Like Eq.~\eqref{eq:intf}, Eq.~\eqref{eq:P_gal_gw} grows as $\omega^2$. The signal therefore has the spectrum of Eq.~\eqref{eq:gwshape}, with $s$ replaced by the frequency-independent
\begin{equation}\label{eq:s_gal}
    s_{\rm gal}\equiv\left(\frac{T_0}{\omega_0}\right)^{2}\mathcal{P}\simeq7.5\times10^{-32}\left(\frac{\langle B_T\rangle}{\mu{\rm G}}\right)^{2}\left(\frac{10^{-2}\,{\rm cm}^{-3}}{\langle n_e\rangle}\right)^{2},
\end{equation}
which depends on the Galactic field and electron density and varies across the sky. This angular dependence allows $\mathcal{O}_{\rm diff}$, as for Galactic ALPs. Our benchmark combines the JF12 field, the NE2001 disc and the ENGAWA-calibrated halo at its nominal density. We select the direction of largest $s_{\rm gal}$ within the TMS footprint, where $s_{\rm gal}=3.0\times10^{-31}$, and compare it with a direction of negligible conversion at similar absolute Galactic latitude. The pointings and sky maps are given in Appendix~\ref{Sec:Appendix_GW_Models}.

For this benchmark, the spectral-shape measurement at $3\,\mu$K reaches $h_c=1.3\times10^{-19}$ at $15$\,GHz, corresponding to $\Omega_{\rm GW}=9.9\times10^{18}$ (Fig.~\ref{fig:GW_strain}). Sky differencing improves the strain reach to $6.8\times10^{-20}$, provided the same stability holds between pointings. The band mean gives the weaker reach $h_c=8.0\times10^{-19}$ at $91.3\,\mu$K absolute accuracy. All these projections omit foregrounds; their effect on sky differencing has not been evaluated.

Varying the regular field, disc and halo models gives a spectral-shape reach of $h_c=(0.49$--$1.9)\times10^{-19}$ at $15$\,GHz, including the no-halo diagnostic\footnote{Restricting the disc models to NE2001 and YMW16, as the analytic exponential--sech$^2$ overestimates the oscillation probability.}. Appendix~\ref{Sec:Appendix_GW_Models} gives the individual results. This modest spread describes the adopted models, but does not include uncertainty in the averaging prescription or the turbulent field.

For comparison, Ref.~\cite{Lella:2024dus} used the absence of an unexplained excess in the cosmic photon background to constrain photons produced by GW conversion in the Galactic magnetic field, obtaining $h_c\lesssim2\times10^{-17}$ at $10$\,GHz. At the same frequency, the projected TMS spectral-shape reach is about $100$ times smaller. The gain combines better temperature sensitivity with observations towards a direction where conversion is stronger than the sky average. Our independent check using ARCADE\,2 is described in Appendix~\ref{Sec:Appendix_GW_Models}.

Galactic conversion also avoids the eighteen-decade range of the cosmological parameter $s$. Its projected strain reach is about three orders of magnitude stronger than that of the weakest cosmological benchmark, $s=10^{-37}$. Nevertheless, even the Galactic sky-difference reach requires a broad background far above the closure density, as discussed next.

\subsection{Energy-density limits and spectral assumptions}\label{Sec:GW_Interpretation}
The gains over existing radio bounds should be distinguished from the energy densities that a physical GW background can carry. Even the strongest cosmological benchmark requires $\Omega_{\rm GW}\gtrsim3\times10^7$ for detection with TMS. The Galactic benchmark requires $\Omega_{\rm GW}\simeq10^{19}$ with the spectral shape, or a few $10^{18}$ with the sky difference. A background with any of these amplitudes across the full TMS band exceeds the critical density by many orders of magnitude.

Figure~\ref{fig:GW_strain} also shows the constraint from the effective number of relativistic species. For $\Delta N_{\rm eff}\lesssim0.1$, the broad-spectrum bound is $\Omega_{\rm GW}\lesssim1.2\times10^{-6}$~\cite{Domcke:2020yzq}, about thirteen orders of magnitude below the strongest TMS energy-density reach. Nucleosynthesis and recombination constrain backgrounds present at the respective epochs. Later production can evade these bounds, but does not remove the closure-density problem.

A narrow spectrum changes both the energy-density comparison and the instrumental response. The cosmological bound constrains the integral $\int\Omega_{\rm GW}\,\dd\ln\nu$, so its bound on the peak amplitude relaxes by approximately $\nu/\Delta\nu$. The peaked-spectrum curve in Fig.~\ref{fig:GW_strain} illustrates this for $\Delta\nu/\nu=10^{-3}$. The TMS curves, however, assume a broad spectrum and cannot be applied directly to such a line.

If a line lies within one of the $N=40$ sub-bands, subtracting the band mean retains $\sqrt{1-1/N}=98.7\%$ of its template norm. The absolute observable instead averages the occupied channel with the other $39$. At fixed \emph{channel-averaged} temperature excess near the band centre, this gives a strain reach about $20\%$ weaker than the broad-template shape reach, and about $6.5$ times weaker than the broad-template band mean for $\mathcal O_{\rm abs}$. At fixed \emph{peak} $\Omega_{\rm GW}$, there is an additional dilution by the line width relative to the $0.25$\,GHz channel width. A narrow-line forecast therefore requires integration over the channel response and a trials correction for the unknown line frequency; neither is included here. Narrowing the spectrum does not make the quoted TMS reach competitive with the energy-density bounds. Both conversion channels would require much greater temperature sensitivity to probe a physically allowed background~\cite{He:2023xoh}.

\section{Conclusions}\label{Sec:Conclusions}
Across the $10$--$20$\,GHz TMS band, the spectral shape gives the strongest limits on all three isotropic signals. Removing the band mean costs much of the signal, but also removes the common calibration error. The remaining variation can be measured at the relative precision of the individual sub-bands.

For cosmological ALPs the spectral-shape measurement improves on FIRAS by a factor of $5$--$15$ over $2\times10^{-9}$--$10^{-4}$\,eV. This ratio is independent of the assumed field. At $B_{\rm rms}^0=1$\,nG and $f=1/3$, the best reach is $g_{a\gamma}=7.0\times10^{-13}$\,GeV$^{-1}$. TMS improves on the astrophysical bounds that do not assume ALP dark matter for $B_{\rm rms}^0\gtrsim0.05$\,nG, compared with $0.68$\,nG for FIRAS.

For CMB--ALP conversion in the Galactic magnetic field, the forecast is set by the electron density far from the disc. Disc-only models, as in previous forecasts, would give constraints at masses below $10^{-16}$\,eV comparable to the X-ray bounds, but the observed hot halo suppresses the conversion except in a narrow resonance window at $3\times10^{-13}$--$2\times10^{-12}$\,eV. There the spectral-shape reach is $(3.7$--$11)\times10^{-11}$\,GeV$^{-1}$ for halos within the range of the ENGAWA simulations, about the CAST bound, and $2.4\times10^{-10}$\,GeV$^{-1}$ for the $\beta$-model. None of the models with a hot halo surpasses the astrophysical bounds.

For dark photons, TMS would improve on the COBE/FIRAS bound on the kinetic mixing by an order of magnitude with the spectral-shape observable, and by a factor $\simeq2$ with the absolute one at $91.3\,\mu$K, from $1.9\times10^{-15}$ to $10^{-4}$\,eV, for resonances both after and before recombination.

For a broad stochastic GW background converting over cosmological magnetic fields, the spectral-shape measurement would improve on the ARCADE\,2 strain bound by a factor of about $44$ at $10.5$\,GHz, and the band mean by about $7$. For Galactic conversion, the benchmark regular-field model gives $h_c\simeq1.3\times10^{-19}$ from the spectral shape and $6.8\times10^{-20}$ from sky differencing at $15$\,GHz, improving on earlier limits~\cite{Lella:2024dus,Ito:2023nkq}. These forecasts depend on the adopted averaging prescription and omit turbulence.
The energy density required even at the stronger limit lies far above closure. 

Realising the projected gains over FIRAS requires measuring relative temperatures to $3\,\mu$K with independent sub-band errors. The Galactic sky-difference forecast also requires that stability between pointings. The absolute limits assume a known reference temperature. Including the uncertainty of the external CMB temperature measurement or adopting $1$\,mK absolute accuracy removes the gain over FIRAS from the band mean alone.

Foreground control is particularly important in this low-frequency band. Fitting its amplitudes freely absorbs the band mean, while external priors allow both the mean and the shape to contribute. For dark photons and GWs, external priors of $10\%$ on all five foreground parameters weaken the shape limits by a factor of $4.6$, falling to $2.2$ for $1\%$ priors. For cosmological ALPs the corresponding factors range from $3.5$ to $4.5$ and from $1.6$ to $2.2$, depending on mass (Appendix~\ref{Sec:Appendix_Foregrounds}). Lower-frequency observations such as QUIJOTE~\cite{Rubino-Martin:2023fya} can help determine how much of the projected improvement survives in a sky measurement.

\section*{Acknowledgements}
We thank Ángela María Arriero-López for useful information on TMS sensitivity determination and Miguel Ángel Sánchez Conde for useful insights on Galactic electron-density models.

JTC acknowledges support from the Generalitat Valenciana through PROMETEO PROJECT CIPROM/2022/13 and from MCIN/AEI (10.13039/501100011033) through Project PID2025-171322NB-C21, from the research grant TAsP (Theoretical Astroparticle Physics) funded by \textsc{infn}, and from the Italian Ministry of University and Research (MIUR) via the PRIN 2022 Project No. 2022F2843 ``Addressing systematic uncertainties in searches for dark matter''. 
This work has been supported by the European Research Area (ERA) via the UNDARK project (project number 101159929) and by the MICINN through the grant ``DarkMaps'' PID2022-142142NB-I00. 
JARM acknowledges financial support from the Spanish MCIN/AEI/10.13039/501100011033, project ref. PID2023-151567NB-I00. This work is part of grant CEX2025-001609-S, awarded to the Instituto de Astrof\'isica de Canarias under the Severo Ochoa Centre of Excellence program and funded by MICIU/AEI.

We used large language models to help write and test the numerical code, produce the figures, check the manuscript for internal consistency and edit its language. The physical assumptions, methods and conclusions are the authors' own. Results from this code were validated against analytic limits, published results and public codes, as described in the text, and all references were checked against the original sources. The authors take full responsibility for the content and results presented in this work.
\appendix

\section{Galactic conversion: numerical treatment and model systematics}\label{Sec:Appendix_Galactic}

\subsection{Numerical treatment of Galactic ALP conversion}\label{Sec:Appendix_Numerics}
The propagation calculation below concerns Galactic ALPs; the separate approximation used for GWs is discussed in Sec.~\ref{Sec:Appendix_GW_Models}. We keep the regular magnetic field. Random and striated components are omitted from the forecasts, and their possible contribution is discussed in Sec.~\ref{Sec:Appendix_Turbulence}. In the basis $(A_l,A_b,a)$, the photon components lie along Galactic longitude and latitude. The initially unpolarised beam and its propagation across a domain are described by

\begin{equation}\label{eq:densitymatrix}
    \rho_0 = {\rm diag}\left(\tfrac12, \tfrac12, 0\right), \qquad
    \rho \rightarrow T_i\, \rho\, T_i^\dagger, \qquad
    T_i = \exp\left(-i\,\mathcal{M}_i\,\delta\ell\right), \qquad
    P_{\gamma\to a} = {\rm Re}\,\rho_{33}\,.
\end{equation}

Here $\mathcal M_i$ is the mixing matrix in a domain of length $\delta\ell=0.1$\,kpc. We integrate to $d_{\rm max}=50$\,kpc, beyond which the regular field vanishes. When the variation of the plasma or mass phase is poorly resolved on this grid, we use the weak-conversion solution,

\begin{equation}\label{eq:coherent}
    P_{\gamma\to a} = \frac12\sum_{i=l,b}\left|\int_0^{d_{\rm max}}\dd\ell\;\Delta_{\gamma a,i}(\ell)\,
    \exp\left[i\int_0^{\ell}\dd\ell'\,q(\ell')\right]\right|^2,
    \qquad \Delta_{\gamma a,i} = \frac{g_{a\gamma}B_i}{2}\,,
\end{equation}
where $B_l$ and $B_b$ are the components of the transverse field and $q(\ell)\equiv\Delta_{\rm pl}(\ell)-\Delta_a$ is the wavenumber mismatch between photon and ALP. We compute each curve at $g_{a\gamma}=10^{-12}$\,GeV$^{-1}$ and verify its $g_{a\gamma}^2$ scaling numerically.
Our implementation reproduces the JF12 field and the mixing terms of the public \texttt{gammaALPs} code~\cite{Meyer:2021pbp} to a relative $10^{-15}$ and $10^{-7}$, respectively. In Eq.~\eqref{eq:coherent} $q$ is taken to vary linearly across each step, so that the phase is integrated exactly and each step contributes a Fresnel integral in closed form, with no oscillation to resolve numerically. Where both are valid, Eqs.~\eqref{eq:densitymatrix} and~\eqref{eq:coherent} agree to $1\%$. Where level crossings are isolated, Eq.~\eqref{eq:coherent} agrees with the Landau--Zener result of Eq.~\eqref{eq:landauzener}, summed over crossings and averaged over polarisation, to $0.1\%$; where two crossings merge, near the highest plasma frequency along the path, the Landau--Zener sum adds them incoherently, misses their interference and can overestimate $P_{\gamma\to a}$ by more than an order of magnitude.

With NE2001 or a halo, the domains of Eq.~\eqref{eq:densitymatrix} are inadequate at every mass, since the plasma phase across $0.1$\,kpc reaches $10^3$\,rad or more near the disc. We therefore evaluate Eq.~\eqref{eq:coherent}, with or without a halo, on steps of $1.6$\,pc and keep only the masses at which the result changes by less than $10\%$ when the step is quadrupled. In the resonance window this holds already at $0.1$\,kpc. Away from it the conversion is off resonance and too small, $P_{\gamma\to a}\sim10^{-18}$ at $g_{a\gamma}=10^{-12}$\,GeV$^{-1}$, to survive the step test at most masses. At this off-resonance probability a detection would require $g_{a\gamma}\gtrsim10^{-7}$\,GeV$^{-1}$, outside the range of Fig.~\ref{fig:Axion_Halo_Family}. Within the resonance windows of the strongest halos, $s\geq0.3$ and the $\beta$-model, we refine further, to steps of $0.8$\,pc checked against $1.6$\,pc and masses spaced by $0.3$--$0.7\%$.

The full-sky maps used to select the pointings, in Sec.~\ref{Sec:Galactic_Axions} and in Appendix~\ref{Sec:Appendix_MW_B}, are computed on $0.1$\,kpc steps at $N_{\rm side}=64$. This is adequate for ranking directions in the resonance window, but does not resolve the finest structure of the Unger--Farrar model (UF23); the curves themselves are computed at the selected directions with the converged method above.

\subsection{ALP systematics from the magnetic-field and electron-density models}\label{Sec:Appendix_MW_B}

The Galactic forecast of Sec.~\ref{Sec:Galactic_Axions} rests on three models, none of them known to better than a factor of order unity where the conversion takes place: the transverse magnetic field, the electron density of the disc, and that of the hot halo. We quantify their effect by repeating the full analysis for two magnetic-field models, JF12~\cite{Jansson:2012pc} and the base model of UF23~\cite{Unger:2023lob}, three disc models, the analytic exponential--sech$^2$ disc~\cite{Ruiz-Granados:2010xwh} and the pulsar-dispersion models NE2001~\cite{Cordes:2002wz} and YMW16~\cite{Yao:2017kuv}, and three descriptions of the halo: none, the ENGAWA-calibrated NFW halo ($s=1$) and the $\beta$-model of Ref.~\cite{Miller:2015mb}. Each field model is evaluated in its own Galactocentric frame, since JF12 and UF23 place the Sun at $8.5$ and $8.178$\,kpc respectively. As in the main text, only the regular field is used. Each of the eighteen combinations is evaluated at its own pointing, selected on its own sky map under the survey mask, since a model should not be penalised for preferring a direction that another model disfavours, and with the method of Sec.~\ref{Sec:Galactic_Axions} and Appendix~\ref{Sec:Appendix_Numerics}, refined to $0.8$\,pc across each resonance window, whose reach is quoted as the minimum of the running median over $\pm3\%$ in mass.

\begin{figure}[!ht]
\begin{center}
\includegraphics[width=\textwidth]{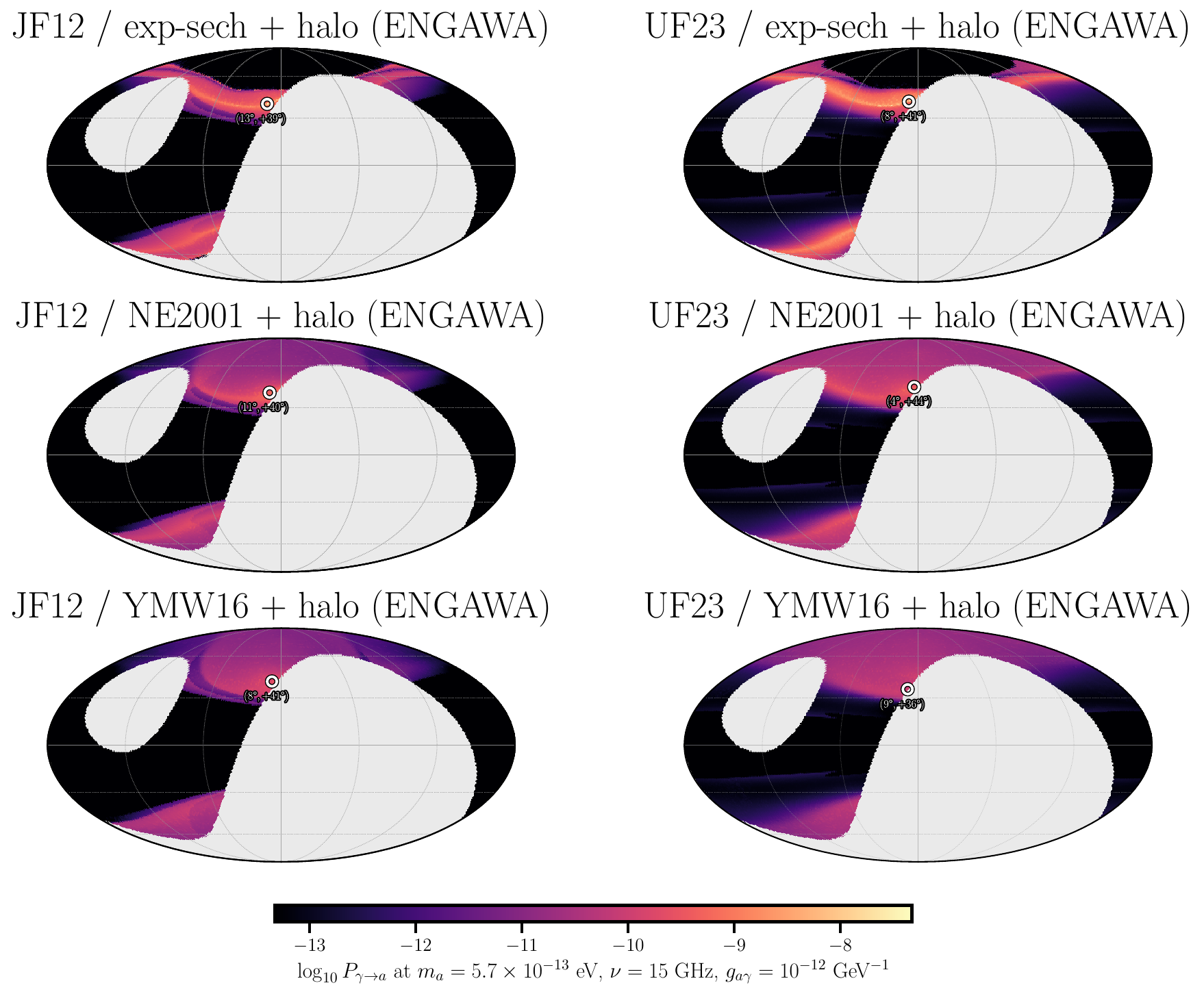}
\caption{Conversion probability over the full sky at the resonance mass of the ENGAWA halo, $m_a=5.7\times10^{-13}$\,eV, at $\nu=15$\,GHz and $g_{a\gamma}=10^{-12}$\,GeV$^{-1}$, for the two magnetic-field models (columns) and the three disc models (rows), each with the ENGAWA-calibrated halo, on a common logarithmic colour scale. Grey marks the sky outside the TMS survey footprint, and circles the selected direction in each case.}
\label{fig:Axion_Maps_Models}
\end{center}
\end{figure}

Figure~\ref{fig:Axion_Maps_Models} shows the conversion probability at the resonance mass of the ENGAWA halo for the six field and disc combinations. With a halo, the conversion is concentrated in bands at $|b|\simeq35^\circ$--$50^\circ$: these are the lines of sight whose closest approach to the Galactic centre passes where the halo plasma frequency equals $m_a$, which is the geometric origin of the resonance window discussed in Sec.~\ref{Sec:Galactic_Axions}. The disc model changes the brightness and the extent of the bands but not their location, and all six selected directions lie at $l=4^\circ$--$13^\circ$, $b=+36^\circ$ to $+44^\circ$. The $\beta$-model, being denser, moves the band to larger angles from the centre, and its selected directions are more spread, over $l=11^\circ$--$49^\circ$ and $b=-5^\circ$ to $+51^\circ$. Without a halo, the brightest observable directions lie at $b=+34^\circ$ to $+54^\circ$, except for UF23/NE2001, which prefers the Galactic plane, $(l,b)=(40^\circ,0^\circ)$, where the small-scale structure of NE2001 produces level crossings.

\begin{figure}[!ht]
\begin{center}
\includegraphics[width=\textwidth]{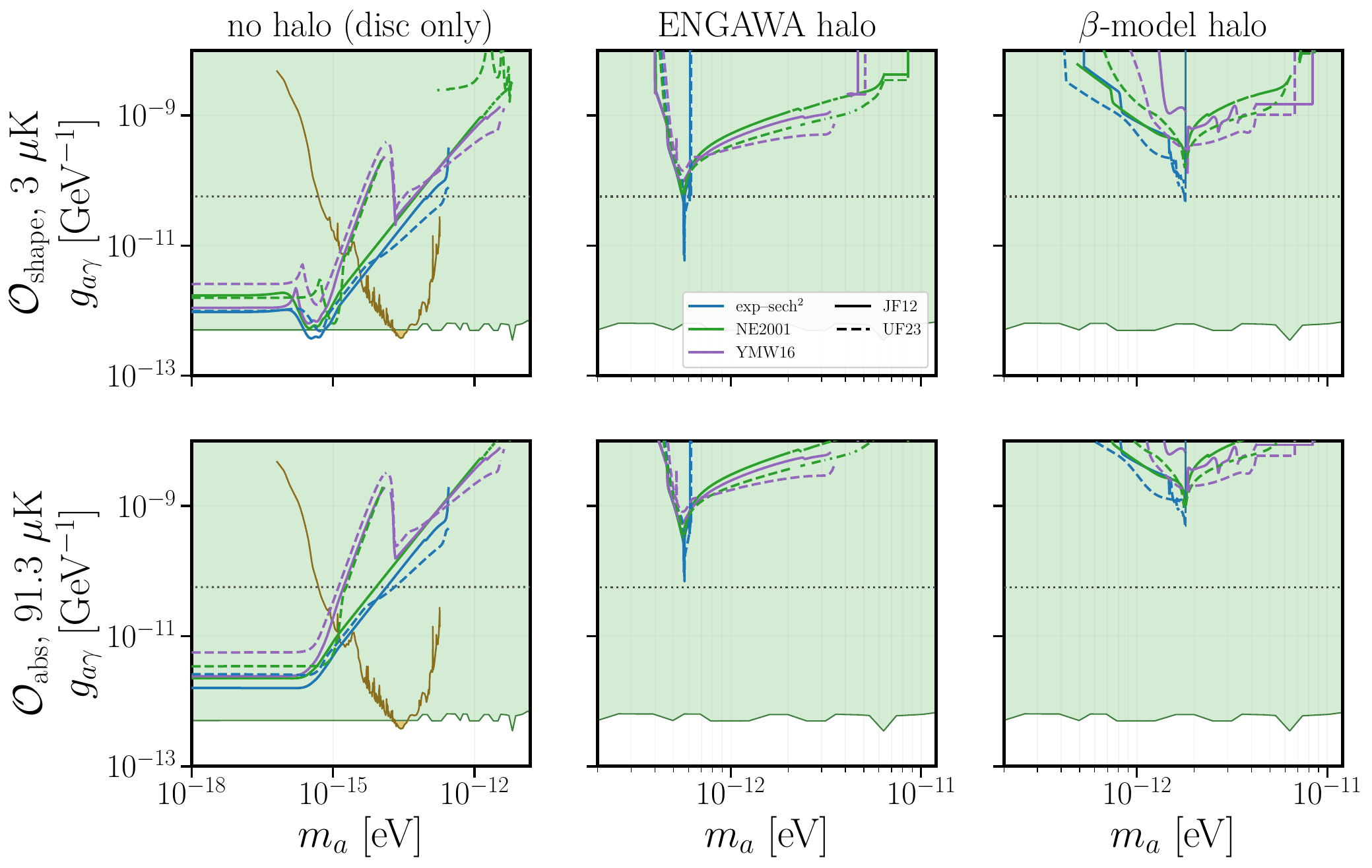}
\caption{Projected $95\%$ C.L.\ reach for $\mathcal{O}_{\rm shape}$ at $3\,\mu$K (top) and $\mathcal{O}_{\rm abs}$ at $91.3\,\mu$K (bottom), for the six combinations of magnetic-field and disc model, without a halo (left), with the ENGAWA-calibrated NFW halo (centre) and with the $\beta$-model halo (right); note the different mass range of the left column. Colour denotes the disc model and line style the field model. Only converged masses are drawn, and each halo curve ends at the highest plasma frequency along its line of sight. The green region and the dotted line are as in Fig.~\ref{fig:Axion_Halo_Family}.}
\label{fig:Axion_Systematics}
\end{center}
\end{figure}

Adding a hot halo has the largest effect in Table~\ref{tab:systematics} and Fig.~\ref{fig:Axion_Systematics}. At fixed field and disc, the $\mathcal O_{\rm shape}$ reach weakens by a factor of $85$--$150$ for ENGAWA or $130$--$1000$ for the $\beta$-model (up to $\simeq230$ and $\simeq1500$ for $\mathcal O_{\rm abs}$ and $\mathcal O_{\rm diff}$). The best mass rises by three to four orders of magnitude. In the disc-only comparison, the six field and disc combinations span a factor of $3.3$--$3.6$. The disc model contributes up to a factor of $2.5$ at fixed field, and the field up to $2.3$ at fixed disc. The exponential--sech$^2$ disc gives the strongest reach. With no halo, as in Ref.~\cite{Mehta:2025slu}, $\mathcal O_{\rm diff}$ improves on the astrophysical bounds for every combination, by up to a factor of $3.7$.

Among models with a halo, ENGAWA gives a window near $(5.5$--$5.7)\times10^{-13}$\,eV and a spread in reach of about $3.5$ across the field and disc choices. The $\beta$-model puts the deepest part of the window at $(1.8$--$1.9)\times10^{-12}$\,eV, with a spread of $5$--$10$. In particular, YMW16 selects lower latitudes where the disc contributes more to the plasma frequency. Switching between the two halos at fixed field and disc changes the reach by a factor of $1.6$--$7$ and moves the window by about a factor of three in mass. NE2001 and YMW16 also allow crossings in dense gas near the Sun. This branch extends to $(4.6$--$8.6)\times10^{-12}$\,eV but reaches only $g_{a\gamma}\gtrsim7\times10^{-10}$\,GeV$^{-1}$.

For the spectral-shape observable the strongest median-smoothed reach among the twelve combinations with a halo is $4.1\times10^{-11}$\,GeV$^{-1}$ (UF23, exponential--sech$^2$ disc and ENGAWA). This lies a factor of about $65$ above the astrophysical bounds at that mass. Even the deepest isolated shape minimum stays at least a factor of eight above them. The conclusion that the Galactic forecast falls short of the existing astrophysical bounds therefore survives the changes of field, disc and halo model.

\begin{table}[!ht]
\centering
\caption{Projected $95\%$ C.L.\ reach in $g_{a\gamma}$ [GeV$^{-1}$] for each combination of magnetic-field and disc model, without a halo and with the two halo models, each at its own pointing; $\mathcal{O}_{\rm abs}$ at $91.3\,\mu$K and the other observables at $3\,\mu$K. Without a halo the entry is the best reach over all masses; with a halo it is the reach across the resonance window (minimum of the running median over $\pm3\%$ in mass). The spread is the ratio of the weakest to the strongest entry in each block.}
\label{tab:systematics}
\begin{tabular}{lccc}
\hline
model & $\mathcal{O}_{\rm abs}$ & $\mathcal{O}_{\rm diff}$ & $\mathcal{O}_{\rm shape}$ \\
\hline
\multicolumn{4}{l}{\emph{no halo}} \\
JF12 / exp--sech$^2$ & $1.6\times10^{-12}$ & $1.4\times10^{-13}$ & $3.8\times10^{-13}$ \\
JF12 / NE2001 & $2.3\times10^{-12}$ & $1.9\times10^{-13}$ & $5.4\times10^{-13}$ \\
JF12 / YMW16 & $2.4\times10^{-12}$ & $2.1\times10^{-13}$ & $6.4\times10^{-13}$ \\
UF23 / exp--sech$^2$ & $2.5\times10^{-12}$ & $2.2\times10^{-13}$ & $4.9\times10^{-13}$ \\
UF23 / NE2001 & $3.4\times10^{-12}$ & $3.0\times10^{-13}$ & $6.3\times10^{-13}$ \\
UF23 / YMW16 & $5.6\times10^{-12}$ & $4.9\times10^{-13}$ & $1.2\times10^{-12}$ \\
spread & $3.5$ & $3.6$ & $3.3$ \\
\hline
\multicolumn{4}{l}{\emph{ENGAWA halo}} \\
JF12 / exp--sech$^2$ & $3.3\times10^{-10}$ & $2.8\times10^{-11}$ & $5.7\times10^{-11}$ \\
JF12 / NE2001 & $3.7\times10^{-10}$ & $3.1\times10^{-11}$ & $6.4\times10^{-11}$ \\
JF12 / YMW16 & $5.5\times10^{-10}$ & $4.6\times10^{-11}$ & $9.4\times10^{-11}$ \\
UF23 / exp--sech$^2$ & $2.4\times10^{-10}$ & $2.0\times10^{-11}$ & $4.1\times10^{-11}$ \\
UF23 / NE2001 & $4.3\times10^{-10}$ & $3.6\times10^{-11}$ & $7.4\times10^{-11}$ \\
UF23 / YMW16 & $8.3\times10^{-10}$ & $7.1\times10^{-11}$ & $1.4\times10^{-10}$ \\
spread & $3.5$ & $3.5$ & $3.5$ \\
\hline
\multicolumn{4}{l}{\emph{$\beta$-model halo}} \\
JF12 / exp--sech$^2$ & $1.1\times10^{-9}$ & $8.3\times10^{-11}$ & $9.7\times10^{-11}$ \\
JF12 / NE2001 & $1.4\times10^{-9}$ & $1.2\times10^{-10}$ & $2.4\times10^{-10}$ \\
JF12 / YMW16 & $3.6\times10^{-9}$ & $3.1\times10^{-10}$ & $6.3\times10^{-10}$ \\
UF23 / exp--sech$^2$ & $6.9\times10^{-10}$ & $5.2\times10^{-11}$ & $6.5\times10^{-11}$ \\
UF23 / NE2001 & $1.1\times10^{-9}$ & $9.2\times10^{-11}$ & $1.9\times10^{-10}$ \\
UF23 / YMW16 & $1.8\times10^{-9}$ & $1.5\times10^{-10}$ & $3.0\times10^{-10}$ \\
spread & $5.3$ & $6.0$ & $9.7$ \\
\hline
\end{tabular}
\end{table}

\subsection{Random and striated magnetic fields}\label{Sec:Appendix_Turbulence}
We neglect the random and striated components of the Galactic magnetic field. Their effect on photon--ALP conversion has been studied for TeV gamma rays~\cite{Mirizzi:2007hr} and, for the Milky Way, in Ref.~\cite{Carenza2021}. In Eq.~\eqref{eq:coherent}, a random field adds to $B_i$ inside the integral. For a zero-mean component at fixed electron density, its cross term with the regular field vanishes on average, so the mean probabilities add.

Below the resonance window, $m_a\ll\omega_{\rm pl}$, the mismatch is set by the plasma: $|q|\simeq\omega_{\rm pl}^2/(2\omega)\sim10^2$--$10^3$\,pc$^{-1}$ in the halo at $15$\,GHz. The random-field contribution therefore probes subparsec structure. Well above the window, the mass term increases $|q|$ again.

For a constant $q$, Eq.~(S24) of Ref.~\cite{Fiorillo2026} gives the ensemble-averaged conversion probability in terms of the one-dimensional transverse-field spectrum $\Psi_{|q|}$. With the factor $1/2$ for unpolarised incident photons, our convention gives
\begin{equation}\label{eq:turbulent_alp}
    \langle P_{\gamma\to a}\rangle
    \simeq\frac{\pi}{4}\,g_{a\gamma}^2 \delta B_{\rm rms}^2 L\,\Psi_{|q|}.
\end{equation}
Here $\delta B_{\rm rms}^2=\langle|\delta\mathbf B|^2\rangle$, and $\Psi$ depends on the injection and dissipation wavenumbers and the spectral index. For an illustrative benchmark, $\delta B_{\rm rms}=1\,\mu$G over $L=10$\,kpc of halo with $n_e=10^{-4}$\,cm$^{-3}$, a Kolmogorov spectrum injected at $2\pi/k_L=10$\,pc and no dissipation cutoff, we obtain $\langle P_{\gamma\to a}\rangle\simeq1.5\times10^{-12}$ at $15$\,GHz and $g_{a\gamma}=10^{-12}$\,GeV$^{-1}$. In this idealised low-mass limit, $\Psi_{|q|}\propto|q|^{-5/3}$ and hence $P\propto\nu^{5/3}$. Applying the spectral-shape observable to $-P(\nu)/g(x)$ gives $g_{a\gamma}\simeq8.6\times10^{-10}$\,GeV$^{-1}$, about $15$ times above CAST. This is an illustrative uniform-halo estimate, not an additional sensitivity curve; it assumes no small-scale damping and omits foregrounds.

At an isolated level crossing, provided the field varies slowly across the conversion region, the random component adds its variance $\langle\delta B_T^2\rangle$ to $|\mathbf B_T|^2$ in Eq.~\eqref{eq:landauzener}. For a random field comparable to the regular one, this increases the mean probability by a factor of order unity and modestly improves the coupling reach. Omitting these components is therefore conservative for the ensemble-averaged probability, though not necessarily for an individual realisation or a sky difference.

For Galactic GWs, $q_g=\Delta_{\rm pl}$, so the same dependence on small-scale magnetic power applies. The forecast in Sec.~\ref{Sec:Galactic_GW} includes only the regular field; its model spread does not account for turbulence.

Further uncertainties affect the ALP forecast. The halo models describe the halo anisotropy only through the ENGAWA DM map or not at all ($\beta$-model), and NE2001 and YMW16 are extrapolated beyond the pulsar sample to which they were fitted; it is in this outer region, rather than near the disc where the field is strongest, that the conversion is decided.

\subsection{Galactic graviton conversion: model dependence}\label{Sec:Appendix_GW_Models}
We apply Eq.~\eqref{eq:P_gal_gw} to the regular JF12 and UF23 fields, the NE2001 and YMW16 discs, and the halo models used for ALPs. The strongest signal within the TMS footprint is paired with the faintest accessible direction within $8^\circ$ in $|b|$. For a single pointing, $h_c\propto s_{\rm gal}^{-1/2}\propto\langle n_e\rangle/\langle B_T\rangle$; for the sky difference, $h_c\propto|s_{{\rm gal},A}-s_{{\rm gal},B}|^{-1/2}$. Table~\ref{tab:systematics_gw} gives the resulting reaches.

\begin{figure}[!ht]
\begin{center}
\includegraphics[width=\textwidth]{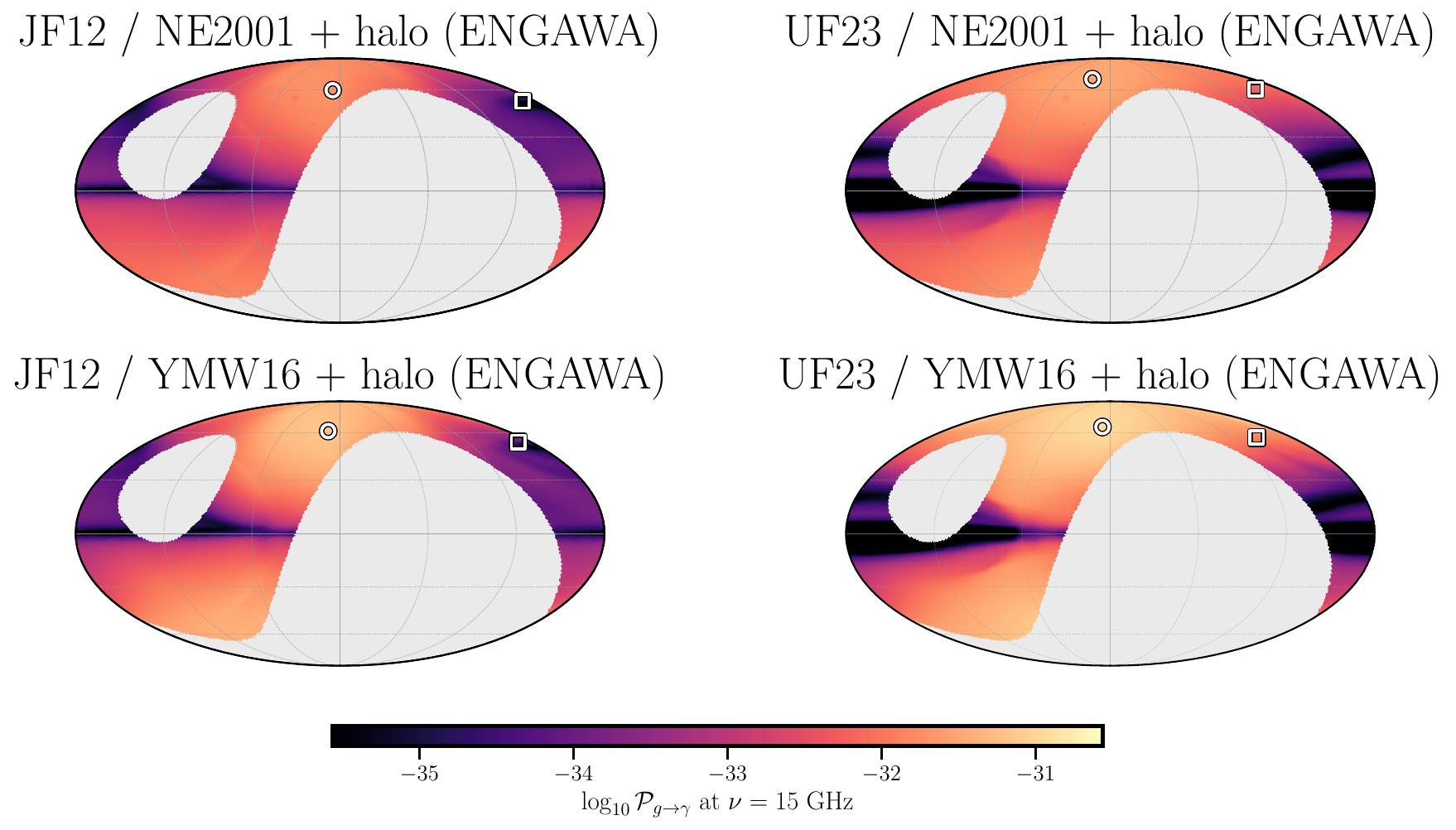}
\caption{Graviton--photon conversion probability over the full sky at $\nu=15$\,GHz, Eq.~\eqref{eq:P_gal_gw}, for JF12 and UF23 (columns) and the NE2001 and YMW16 discs (rows), each with the ENGAWA-calibrated halo, on a common logarithmic colour scale. Grey marks the sky outside the TMS survey footprint. Circles mark the selected direction and squares the comparison field for $\mathcal{O}_{\rm diff}$.}
\label{fig:GW_Galactic_Maps}
\end{center}
\end{figure}

For the JF12/NE2001 benchmark with the nominal ENGAWA halo, the signal and comparison directions are $(l,b)=(7.7^\circ,+59.7^\circ)$ and $(191.5^\circ,+52.0^\circ)$. The former has $\langle B_T\rangle=0.46\,\mu$G, $\langle n_e\rangle=2.3\times10^{-3}$\,cm$^{-3}$ and $s_{\rm gal}=3.0\times10^{-31}$, or $4.6$ times the all-sky mean; the latter has negligible conversion. The maps in Fig.~\ref{fig:GW_Galactic_Maps} trace $(\langle B_T\rangle/\langle n_e\rangle)^2$: the dense disc suppresses conversion near the plane, favouring high northern latitudes towards the inner Galaxy.

\begin{table}[!ht]
\centering
\caption{Projected $95\%$ C.L.\ reach in $h_c$ at $15$\,GHz from Galactic graviton--photon conversion, Eq.~\eqref{eq:P_gal_gw} with $L=20$\,kpc, for each combination of magnetic-field and disc model, without a halo and with the two halo models, each at its own pointing; $\mathcal{O}_{\rm abs}$ at $91.3\,\mu$K and the other observables at $3\,\mu$K. $^\dagger$The exponential--sech$^2$ rows are shown for reference and excluded from the spread, which is the ratio of the weakest to the strongest of the four other entries in each block.}
\label{tab:systematics_gw}
\begin{tabular}{lccc}
\hline
model & $\mathcal{O}_{\rm abs}$ & $\mathcal{O}_{\rm diff}$ & $\mathcal{O}_{\rm shape}$ \\
\hline
\multicolumn{4}{l}{\emph{no halo}} \\
JF12 / exp--sech$^2$\,$^\dagger$ & $1.3\times10^{-21}$ & $1.1\times10^{-22}$ & $2.0\times10^{-22}$ \\
JF12 / NE2001 & $7.7\times10^{-19}$ & $6.5\times10^{-20}$ & $1.2\times10^{-19}$ \\
JF12 / YMW16 & $4.0\times10^{-19}$ & $3.4\times10^{-20}$ & $6.4\times10^{-20}$ \\
UF23 / exp--sech$^2$\,$^\dagger$ & $1.0\times10^{-21}$ & $9.7\times10^{-23}$ & $1.6\times10^{-22}$ \\
UF23 / NE2001 & $5.9\times10^{-19}$ & $5.6\times10^{-20}$ & $9.3\times10^{-20}$ \\
UF23 / YMW16 & $3.1\times10^{-19}$ & $3.0\times10^{-20}$ & $4.9\times10^{-20}$ \\
spread & $2.5$ & $2.2$ & $2.5$ \\
\hline
\multicolumn{4}{l}{\emph{ENGAWA halo}} \\
JF12 / exp--sech$^2$\,$^\dagger$ & $3.8\times10^{-21}$ & $3.2\times10^{-22}$ & $6.0\times10^{-22}$ \\
JF12 / NE2001 & $8.0\times10^{-19}$ & $6.8\times10^{-20}$ & $1.3\times10^{-19}$ \\
JF12 / YMW16 & $4.4\times10^{-19}$ & $3.7\times10^{-20}$ & $7.0\times10^{-20}$ \\
UF23 / exp--sech$^2$\,$^\dagger$ & $3.1\times10^{-21}$ & $2.6\times10^{-22}$ & $4.9\times10^{-22}$ \\
UF23 / NE2001 & $6.1\times10^{-19}$ & $5.7\times10^{-20}$ & $9.7\times10^{-20}$ \\
UF23 / YMW16 & $3.4\times10^{-19}$ & $3.1\times10^{-20}$ & $5.4\times10^{-20}$ \\
spread & $2.4$ & $2.2$ & $2.4$ \\
\hline
\multicolumn{4}{l}{\emph{$\beta$-model halo}} \\
JF12 / exp--sech$^2$\,$^\dagger$ & $2.2\times10^{-19}$ & $1.9\times10^{-20}$ & $3.5\times10^{-20}$ \\
JF12 / NE2001 & $1.2\times10^{-18}$ & $1.0\times10^{-19}$ & $1.9\times10^{-19}$ \\
JF12 / YMW16 & $8.0\times10^{-19}$ & $6.8\times10^{-20}$ & $1.3\times10^{-19}$ \\
UF23 / exp--sech$^2$\,$^\dagger$ & $2.2\times10^{-19}$ & $1.9\times10^{-20}$ & $3.5\times10^{-20}$ \\
UF23 / NE2001 & $9.2\times10^{-19}$ & $9.0\times10^{-20}$ & $1.5\times10^{-19}$ \\
UF23 / YMW16 & $6.5\times10^{-19}$ & $6.5\times10^{-20}$ & $1.0\times10^{-19}$ \\
spread & $1.8$ & $1.6$ & $1.8$ \\
\hline
\end{tabular}
\end{table}

The disc model dominates the spread. Along the benchmark direction, NE2001 and YMW16 give electron columns of $45$ and $24$\,pc\,cm$^{-3}$ within $20$\,kpc, explaining the stronger YMW16 reach. The exponential--sech$^2$ disc gives only $0.07$\,pc\,cm$^{-3}$ and artificially strong limits; its rows are therefore diagnostic only and excluded from the spread.

Within the adopted averaging prescription, the halo has a smaller effect than for resonant ALP conversion. Along the benchmark direction, ENGAWA adds $2$\,pc\,cm$^{-3}$, while the $\beta$-model adds $25$\,pc\,cm$^{-3}$ and weakens the reach by a factor $1.6$--$2$ for the pulsar-fitted discs. The no-halo rows are also diagnostic: without the observed halo, the outer electron density can become low enough for coherent propagation, which the oscillation-averaged prescription does not describe.

Replacing JF12 by UF23 strengthens the strain reach by a factor $1.2$--$1.4$, but leaves more signal in the comparison field. Sky differencing then gains a factor $1.5$--$1.7$ over the spectral shape, compared with $1.9$ for JF12. Varying $L$ from $10$ to $50$\,kpc changes the benchmark reach by at most $25\%$. Beam averaging at $3^\circ$ changes it by at most $2\%$ for the pulsar-fitted models in the table, rising to $8\%$ for YMW16 and the ENGAWA halo with $s=3$. Across the model family, including the no-halo diagnostic, the shape reach spans $h_c=(0.49$--$1.9)\times10^{-19}$. This spread tests the model inputs, not the averaging prescription or the omitted turbulence (Sec.~\ref{Sec:Appendix_Turbulence}).

As a check, applying the ARCADE\,2 channel uncertainties to the all-sky mean of $s_{\rm gal}$ gives $h_c\lesssim1.7\times10^{-17}$ at $10.5$\,GHz. This is close to the $h_c\lesssim2\times10^{-17}$ bound at $10$\,GHz from Ref.~\cite{Lella:2024dus}, although the data and foreground treatments differ. The roughly $100$-fold TMS improvement combines the $44$-fold sensitivity gain of Sec.~\ref{Sec:Results_GW} with a factor $\sqrt{4.6}\simeq2.1$ from selecting a direction brighter than the sky average.

\section{Galactic foregrounds}\label{Sec:Appendix_Foregrounds}

We model the foregrounds as in the PIXIE forecast of Ref.~\cite{Abitbol:2017vwa}, keeping the components that matter below $100$\,GHz: synchrotron emission,
\begin{equation}
    I_\nu^{\rm sync}\propto A_S\left(\frac{\nu}{100\,{\rm GHz}}\right)^{\alpha_S}\left[1+\frac{\omega_S}{2}\ln^2\!\left(\frac{\nu}{100\,{\rm GHz}}\right)\right],
\end{equation}
free-free emission of amplitude $A_{\rm FF}$ at a fixed electron temperature of $7000$\,K, and the SpDust2 template for anomalous microwave emission, of amplitude $A_{\rm SD}$. At the fiducial parameters of Ref.~\cite{Abitbol:2017vwa} they contribute $270$, $180$ and $210\,\mu$K (Rayleigh--Jeans) at $15$\,GHz; thermal dust, the cosmic infrared background and CO lines are below $10^{-3}$ of these in the TMS band. As in Ref.~\cite{Abitbol:2017vwa}, each of the five parameters $p=\{A_S,\alpha_S,\omega_S,A_{\rm FF},A_{\rm SD}\}$ enters linearly through the template $p\,\partial I_\nu/\partial p$ at the fiducial point, and is marginalised in the matched filter of Eq.~\eqref{eq:matchedfilter}: a parameter without prior adds its template to the nuisance templates $A$, while a Gaussian prior of fractional width $w$ adds $w^2\,\mathbf{t}\,\mathbf{t}^{\sf T}$ to the noise covariance, with $\mathbf{t}$ the template in units of $T_{\rm CMB}$.

Table~\ref{tab:foregrounds} gives the resulting weakening of the limits. $\mathcal{O}_{\rm abs}$ measures only the band mean, which any foreground amplitude left free absorbs, so without external information it gives no limit. $\mathcal{O}_{\rm shape}$ survives, but fitting all five parameters from the TMS data alone weakens it by a factor $110$--$120$ for the dark photon and the gravitational waves and $27$--$110$ for the cosmological ALP, whose smooth spectra resemble those of synchrotron and free-free emission, and by $\simeq30$ for the Galactic ALP, whose spectrum rises across the resonance window. The $10\%$ priors on $A_S$ and $\alpha_S$ assumed in Ref.~\cite{Abitbol:2017vwa} reduce the loss only to $\simeq27$, since the parameters left free still span most of the signal. With priors on all five parameters of $10\%$, $1\%$ and $0.1\%$, the $\mathcal{O}_{\rm shape}$ limits weaken by up to $\simeq4.6$, $2.2$ and $1.2$, and those of $\mathcal{O}_{\rm abs}$ by at most $14\%$. Such priors must come from lower-frequency surveys such as QUIJOTE~\cite{Rubino-Martin:2023fya}, extrapolated into the TMS band.

The two observables need not be analysed separately. A single fit to the $40$ sub-bands, with covariance $\sigma_{\rm rel}^2\,\mathbbm{1}+\sigma_{\rm abs}^2\,\mathbf{1}\mathbf{1}^{\sf T}$, where $\sigma_{\rm rel}$ and $\sigma_{\rm abs}$ correspond to the $3\,\mu$K relative stability and the $91.3\,\mu$K absolute accuracy, is equivalent to marginalising over a constant with a Gaussian prior of width $\sigma_{\rm abs}$ instead of leaving it free. Without foregrounds it reduces to the quadrature sum of $\mathcal{O}_{\rm shape}$ and $\mathcal{O}_{\rm abs}$ (Sec.~\ref{Sec:Observables}), which improves on $\mathcal{O}_{\rm shape}$ by less than $1\%$. With foregrounds the two pieces no longer separate: the relative measurement constrains the foreground parameters through the spectral shape, and the absolute calibration then constrains the band mean that they leave. The joint fit therefore recovers part of what the foregrounds take from $\mathcal{O}_{\rm shape}$ when the priors are weak, a median factor $\simeq1.3$--$2.3$ with no priors and $\simeq2.2$--$4.4$ with the priors of Ref.~\cite{Abitbol:2017vwa} (up to $\simeq5$ at some cosmological-ALP masses), while with priors on all five parameters the foregrounds are already fixed and the gain becomes small (last rows of Table~\ref{tab:foregrounds}).

This is a monopole-level estimate. The fiducial amplitudes are all-sky averages, used for every pointing, and the spatial variation of the foregrounds, which a component-separation analysis would exploit, is ignored. $\mathcal{O}_{\rm diff}$, for which the foregrounds differ between the two fields, is not estimated.

\begin{table}[!ht]
\centering
\caption{Factor by which Galactic foregrounds weaken the projected limits on the coupling ($\epsilon$, $g_{a\gamma}$ or $h_c$), for the foreground model of Ref.~\cite{Abitbol:2017vwa} and different external priors on its five parameters: none (all fitted from the TMS data alone), $10\%$ priors on $A_S$ and $\alpha_S$ only, as in Ref.~\cite{Abitbol:2017vwa}, and priors of the given fractional width on all five. ``Shape + abs'' is the joint fit of the $40$ sub-bands with both errors. Ranges span the mass range of each channel; for the Galactic ALP, the resonance windows of the ENGAWA ($s=1$) and $\beta$-model halos. A dash means no limit.}
\label{tab:foregrounds}
\small
\begin{tabular}{llccccc}
\hline
 & & \multicolumn{5}{c}{External priors} \\
Observable & Channel & none & $A_S,\alpha_S$: $10\%$ & all: $10\%$ & all: $1\%$ & all: $0.1\%$ \\
\hline
$\mathcal{O}_{\rm shape}$ & Dark photon & $120$ & $27$ & $4.6$ & $2.2$ & $1.2$ \\
 & Gravitational waves & $110$ & $27$ & $4.6$ & $2.2$ & $1.2$ \\
 & ALP, cosmological & $27$--$110$ & $18$--$27$ & $3.5$--$4.5$ & $1.6$--$2.2$ & $1.2$ \\
 & ALP, Galactic & $29$--$34$ & $19$--$20$ & $3.6$ & $1.7$ & $1.2$ \\
$\mathcal{O}_{\rm abs}$ & all & -- & -- & $1.14$ & $1.00$ & $1.00$ \\
Shape + abs & Dark photon & $85$ & $12$ & $4.5$ & $2.2$ & $1.2$ \\
 & Gravitational waves & $58$ & $10$ & $4.5$ & $2.2$ & $1.2$ \\
 & ALP, cosmological & $18$--$110$ & $3.6$--$12$ & $3.0$--$4.5$ & $1.6$--$2.2$ & $1.2$ \\
 & ALP, Galactic & $13$ & $4.4$ & $3.3$ & $1.7$ & $1.2$ \\
\hline
\end{tabular}
\end{table}

\bibliographystyle{bibi}
\bibliography{biblioTMS.bib}

\end{document}